\documentclass[11pt]{article}
\usepackage{amsmath,amssymb,graphicx,booktabs,placeins}
\usepackage{ragged2e}
\newtheorem{theorem}{Theorem}
\newtheorem{corollary}{Corollary}
\usepackage[journal=jcap,stage=submission,logging=stdout]{jsty3-author}
\DraftwatermarkOptions{stamp=false}
\let\linenumbers\relax
\ExplSyntaxOn
\cs_set:Nn \__jsty_print_header: {}
\ExplSyntaxOff

\title{Closure-Free Bounds on Fast Neutrino Flavor Growth over Three-Dimensional Wavevectors: Applications to Neutron-Star Mergers}
\author*{a,b}{M. Sujan Islam}{sujan4367@gmail.com}{}
\author{a}{M. Morsalin Hasan}{}{}
\author{a}{Sabbir Ahamed}{}{}
\author{a}{T. Islam Rupom}{}{}
\author{a}{S. Hossain Manik}{}{}
\author{a}{M. Shamim Reza}{}{}
\note{b}{Corresponding author.}
\ExplSyntaxOn
\seq_remove_all:Nn \l_emails_seq {}
\ExplSyntaxOff
\affiliation{a}{Department of Physics, Hajee Mohammad Danesh Science and Technology University, Dinajpur-5200, Bangladesh}

\IfFileExists{arxiv_id.tex}{\input{arxiv_id}}{}
\ifdefined\JCAPPreprintID
  \ifdefined\arxivnumber\arxivnumber{\JCAPPreprintID}\fi
\fi
\ifdefined\keywords
\fi

\abstract{\justifying Neutron-star merger transport simulations commonly provide neutrino number densities and fluxes, but fast flavor growth depends on unresolved angular distributions. We derive sharp closure-free growth bounds from these moments and quantify the effects of species-specific constraints. In the local, collisionless linear fast limit, we use a mean--fluctuation decomposition and constructive angular completions, together with realizable pressure and finite-support formulations for prescribed wavevectors. We prove that the grouped growth supremum over all compatible angular measures and real three-dimensional wavevectors equals the spectral norm of a real $4\times4$ matrix times the density-weighted self-interaction scale. The maximum fractional reduction relative to the elementary combined geometric--Schur ceiling is $29.29\%$. Identical heavy-flavor angular measures yield an exact electron-sector supremum. Finite-cap searches reach at least $99\%$ of the grouped supremum in all 120 original synthetic cases and 110 of 120 boundary stress cases. In a survey of 75,279 merger states, all 24,627 available archived Emu evolution rates lie below the grouped ceiling. Independent-species zero-mode brackets have relative widths of at most $1\%$ in 75,189 states. At nonzero shifted wavevectors, $18.36\%$ of the surveyed state--domain--wavevector combinations meet this criterion. The exact grouped ceiling excludes five or more modal e-folds within an assumed 1 ns interval in an additional 7,346 Spectral Einstein Code (SpEC) cells relative to the elementary ceiling. These bounds provide a moment-only screening framework for local linear growth and identify where further angular and transport information is needed.\par}

\begin{document}
\nolinenumbers
\ifdefined\JCAPPreprintID
  \ifdefined\arxivnumber\else\noindent arXiv:\JCAPPreprintID\par\fi
\fi
\ifdefined\keywords\else
  \par
\fi

\section{Introduction}
\label{sec:introduction}

Neutrinos regulate energy and lepton-number exchange in core-collapse supernovae (CCSNe) and neutron-star mergers (NSMs) \cite{JohnsRichersWu2025}. In NSM remnants and accretion disks, absorption of electron neutrinos and electron antineutrinos changes the electron fraction $Y_e$ (protons per baryon), influencing ejecta neutron richness and rapid neutron-capture ($r$-process) nucleosynthesis. Flavor conversion modifies these reaction rates and may affect outflow composition and dynamics; early studies established the relevance of angular distributions to fast conversion in merger remnants \cite{WuTamborra2017}, and merger calculations have investigated such effects through prescribed flavor redistribution and effective conversion models \cite{George2020,LiSiegel2021,Qiu2025,QiuImpact2025,Kawaguchi2026}. Related CCSN studies incorporate collective conversion into radiation hydrodynamics through subgrid prescriptions \cite{LiuHaradaNagakura2026,Akaho2026,WangBurrows2026}. Whether fast flavor conversion can influence these processes depends in part on whether unstable modes grow sufficiently rapidly on the relevant transport and weak-interaction timescales. The existence of an instability alone does not establish such a separation of scales.

Quantum kinetic equations (QKEs) describe the evolution of flavor coherence in a dense neutrino gas \cite{SiglRaffelt1993}. Coherent neutrino--neutrino forward scattering couples different propagation directions and allows collective instabilities \cite{Pantaleone1992,Duan2010,Sawyer2005,Chakraborty2016}. Fast flavor instabilities (FFIs) arise on the self-interaction scale even in the limit of vanishing vacuum oscillation frequencies. In this limit the angular distribution of flavor lepton number (FLN), rather than its detailed energy dependence, governs the collisionless linear dynamics. For an electron--heavy-lepton flavor sector, FLN reduces to electron lepton number (ELN) when the heavy-lepton contributions cancel. The dispersion-relation formulation relates exponentially growing temporal modes to complex frequencies at real wavevectors \cite{Izaguirre2017,Capozzi2019,Fiorillo2024}. In the collisionless pure fast limit, a sign change of the relevant angular distribution is necessary for instability; the angular-crossing sufficiency theorem establishes existence under its hypotheses when wavevectors are allowed to vary \cite{Dasgupta2022,Morinaga2022}. Instability existence concerns a specified angular background, whereas the extremal problem determines the supremum of growth over backgrounds compatible with the prescribed moments. In energy-dependent flavor evolution, crossings alone are not generally sufficient: additional conditions involving the phase-space distribution and dispersion response enter the instability criteria \cite{DasguptaMukherjee2025,FiorilloCrossings2026}.

Recent linear-response, single-wave and quasilinear studies examine resonant populations, weak instabilities and feedback on the background \cite{Fiorillo2024,FiorilloEdge2024,FiorilloRaffeltTwoBeam,FiorilloSingleWave2026,FiorilloQuasilinear2026}. Energy-dependent dispersion branches and inverse Landau damping have also been examined in dense neutrino media \cite{KostDuan2026}. Unified dispersion theory and moment-based merger calculations address fast, slow and collisional modes \cite{FiorilloUnified2026,Froustey2026,ViauxJohns2026}, while other studies investigate collisions, spatial structure and time-dependent crossings \cite{Takahashi2026,ZaizenCollisional2026,XiongWu2026}. Angle-resolved postmerger calculations emphasize competition with attenuation and advection \cite{Urquilla2026}; three-flavor Boltzmann transport studies examine the role of muonic interactions \cite{NgBoltzmann2026}. These developments motivate isolating the local, linear, collisionless fast-growth problem within the broader QKE dynamics. A bound on the temporal growth rate can constrain the number of modal e-folds within a prescribed interval for a frozen collisionless background; it does not determine the interval available for growth in an evolving flow.

Resolving the angular distributions at every spatial point in a global simulation is computationally demanding. Two-moment (M1) transport instead evolves zeroth and first angular moments and uses a closure to supply higher moments \cite{Minerbo1978,Levermore1984,Foucart2024}. The shifted zero-mode approach relates the linear flavor spectrum to angular moments through second order \cite{Dasgupta2018,Johns2020}. Angular reconstruction and crossing indicators have been investigated using low-order moments and comparisons with angular transport \cite{Abbar2020,JohnsNagakura2021,NagakuraJohns2021,Richers2022}. Nonaxisymmetric fast instabilities have also been investigated using low-order moments in CCSN backgrounds \cite{AbbarHaradaNagakura2025}; recent crossing classifiers for CCSNe and NSMs highlight the importance of heavy-lepton angular information \cite{Chakraborty2026ML}. Three-dimensional (3D) moment evolution and moment-based linear stability analyses have extended the treatment of FFIs to NSM conditions \cite{Grohs2023,Grohs2024,Froustey2024}, while quantum closure studies address the pressure moments of flavor coherence \cite{Kneller2025,Froustey2025ME}. Local particle-in-cell (PIC) calculations provide complementary information on angular flavor evolution and asymptotic states \cite{RichersEmu2021,Richers2024}. These approaches provide growth estimates for specified angular distributions or moment closures. The resulting rates, however, depend on angular information not fixed by the supplied density and flux moments. The supremum over moment-compatible backgrounds must therefore be distinguished from a growth estimate obtained with any particular closure. Furthermore, grouping species preserves their summed moments but discards the constraints imposed by their individual fluxes. Even when heavy-lepton species have identical low-order moments, their angular distributions need not coincide. A closure-independent analysis must respect the distinction between the grouped and species-resolved admissible domains.

The available description of the preprint by Tsuzurugi \cite{Tsuzurugi2026} reports fixed-moment compatibility under axial symmetry and an exact shifted-zero-mode growth range. We consider the complementary problem of determining the least upper bound on temporal growth over all compatible angular measures on the sphere and all real 3D wavevectors, given only grouped number densities and arbitrary vector fluxes. Even for collinear input fluxes, the admissible angular distributions need not be axisymmetric. A sharp bound requires both a uniform exclusion of larger rates and a demonstration that admissible growing modes can attain or approach the proposed bound, including degenerate moment configurations. A second problem concerns the effect of species-specific constraints at prescribed wavevectors. At shifted zero wavevector the pressure must be restricted to its physically realizable domain; at nonzero wavevectors the directional streaming response must also be retained. These questions distinguish optimization over compatible angular backgrounds from stability analysis of a specified background. They also distinguish unrestricted from prescribed-wavevector growth bounds.

The first objective of this work is to establish pointwise optimal closure-free bounds on temporal fast neutrino flavor growth over grouped moment-compatible angular distributions and arbitrary real 3D wavevectors, characterize their mathematical sharpness, and quantify their rate-exclusion capability in NSM environments. The second objective is to establish physically realizable, species-compatible upper and feasible lower bounds on the maximum growth at shifted zero and prescribed nonzero wavevectors, and to assess angular-closure uncertainty and directional growth characteristics using NSM transport data.

\section{Theoretical framework}
\label{sec:bounds}
We consider a stationary, locally homogeneous, flavor-diagonal neutrino background in a local inertial frame. The background and matter current are held fixed during the linear stability analysis. In the collisionless fast limit, the vacuum Hamiltonian and collision integrals are neglected, so that the linearized flavor dynamics is driven by the angular dependence of neutrino self-interactions \cite{Sawyer2005,Chakraborty2016,Izaguirre2017,Fiorillo2024}. This approximation isolates temporal fast modes from slow and collisional instabilities, which require a more general kinetic treatment \cite{Froustey2026}. We set \(c=\hbar=1\) and consider one \(e\)-\(x\) flavor sector, with \(x\) denoting a heavy-lepton flavor.

Let \(dF_i\) denote a finite nonnegative, energy-integrated number measure on the unit sphere \(S^2\), with \(\boldsymbol v\in S^2\) the velocity direction. For the four species \(i\in\{\nu_e,\bar\nu_e,\nu_x,\bar\nu_x\}\), define the grouped measures
\begin{equation}
 dF_+=dF_{\nu_e}+dF_{\bar\nu_x},\qquad
 dF_-=dF_{\bar\nu_e}+dF_{\nu_x},\qquad dG=dF_+-dF_- .
 \label{eq:grouped-measures}
\end{equation}
The signed measure \(dG\) represents the electron-minus-heavy-lepton FLN; if the heavy-lepton angular measures cancel, it reduces to the ELN distribution \cite{Froustey2024,JohnsNagakura2021}. Equality of the heavy-lepton density and flux moments alone does not imply cancellation of their full angular distributions. The grouped moments are
\begin{equation}
 N_\pm=\int_{S^2}dF_\pm,\qquad
 \boldsymbol F_\pm=\int_{S^2}\boldsymbol v\,dF_\pm,\qquad
 P_\pm=\int_{S^2}\boldsymbol v\boldsymbol v^{\mathsf T}\,dF_\pm .
 \label{eq:moments}
\end{equation}
These are the zeroth, first and second angular moments of the number distribution, respectively. The individual-species moments are defined analogously. We write \(G_0=N_+-N_-\), \(\boldsymbol G_1=\boldsymbol F_+-\boldsymbol F_-\), and \(G_2=P_+-P_-\). Nonnegativity requires \(|\boldsymbol F_i|\leq N_i\), \(P_i\succeq0\), and \(\operatorname{tr}P_i=N_i\); these are number moments, not energy-weighted radiation moments. For prescribed density and flux alone, \(N_i\geq0\) and \(|\boldsymbol F_i|\leq N_i\) are also sufficient: for \(N_i>0\), a pair of antipodal directions along the flux with weights \((N_i\pm|\boldsymbol F_i|)/2\) realizes these moments (any axis suffices for zero flux). A prescribed pressure must additionally satisfy the realizability condition in eq.~\eqref{eq:cone}. For each grouped sector of nonzero mass, the mean velocity is \(\boldsymbol q_\pm=\boldsymbol F_\pm/N_\pm\). A measure of zero mass necessarily has zero flux and pressure. The grouped measures may overlap. They therefore generally differ from the mutually singular Jordan components of \(dG\), whose coupling determines the growth bound in section~\ref{sec:all}.

In the dispersion formulation \cite{Izaguirre2017,Capozzi2019,Fiorillo2024}, write a perturbation as \(S_{\boldsymbol v}\exp(-i\Omega t+i\boldsymbol K\cdot\boldsymbol x)\). For a fixed real homogeneous matter-current potential \((\Lambda^0,\boldsymbol\Lambda)\), the diagonal matter term is \(\Lambda^0-\boldsymbol v\cdot\boldsymbol\Lambda\), while the diagonal self-interaction potential is \(\mu\int_{S^2}(1-\boldsymbol v\cdot\boldsymbol w)\,dG(\boldsymbol w)=\mu(G_0-\boldsymbol v\cdot\boldsymbol G_1)\). We absorb these real diagonal potentials by defining the shifted frequency and wavevector
\begin{equation}
 \omega=\Omega-\Lambda^0-\mu G_0,\qquad
 \boldsymbol k=\boldsymbol K-\boldsymbol\Lambda-\mu\boldsymbol G_1 .
 \label{eq:shifted-variables}
\end{equation}
Here \(\mu=\sqrt{2}G_{\mathrm F}\) when the measures carry physical number density, or \(\mu=\sqrt{2}G_{\mathrm F}N_{\rm ref}\) when all measures are divided by a common reference density \(N_{\rm ref}\). In both conventions \(\omega\) and \(\boldsymbol k\) have dimensions of inverse length in natural units. With these shifts the linearized off-diagonal self-interaction term gives
\begin{equation}
 (\omega-\boldsymbol k\cdot\boldsymbol v)S_{\boldsymbol v}
 =-\mu\int_{S^2}(1-\boldsymbol v\cdot\boldsymbol w)S_{\boldsymbol w}\,dG(\boldsymbol w).
 \label{eq:fast}
\end{equation}
We consider temporal modes (real \(\boldsymbol K\), complex \(\Omega\)), not spatial amplification at complex wavevectors. For real \(\boldsymbol K\), the shifts preserve \(\gamma=\operatorname{Im}\Omega=\operatorname{Im}\omega\) and the set of real wavevectors. The shifted zero mode is \(\boldsymbol k=0\), corresponding to \(\boldsymbol K=\boldsymbol\Lambda+\mu\boldsymbol G_1\), not generally to a spatially homogeneous physical perturbation \cite{Dasgupta2018}. At fixed input moments and matter potential, a prescribed shifted wavevector corresponds to the same physical wavevector for every completion.

For positive grouped masses, define $S=\mu\sqrt{N_+N_-}$ and $\widehat{\boldsymbol k}=\boldsymbol k/S$. A cap on $|\widehat{\boldsymbol k}|$ is a shifted-coordinate restriction, not a physical wavelength restriction. In dimensional expressions below, $S$ is converted to inverse seconds and the physical wavelength is $2\pi c/(S|\boldsymbol K/S|)$, with the wavevector ratio evaluated in consistent natural units.

For \(\operatorname{Im}\omega>0\), let \(u(\boldsymbol v)=(1,\boldsymbol v^{\mathsf T})^{\mathsf T}\), \(J=\operatorname{diag}(1,-1,-1,-1)\), and \(Q=\int u S_{\boldsymbol v}\,dG\). Equation~\eqref{eq:fast} gives \(S_{\boldsymbol v}=-\mu u^{\mathsf T}JQ/(\omega-\boldsymbol k\cdot\boldsymbol v)\). Substitution into the definition of \(Q\) yields the equivalent dispersion condition \cite{Izaguirre2017,Fiorillo2024}
\begin{equation}
 \det\mathcal D(\omega,\boldsymbol k)=0,\qquad
 \mathcal D=I_4+\mu\int_{S^2}
 \frac{u(\boldsymbol v)u(\boldsymbol v)^{\mathsf T}J}
 {\omega-\boldsymbol k\cdot\boldsymbol v}\,dG(\boldsymbol v).
 \label{eq:dispersion-general}
\end{equation}
A nonzero growing mode cannot have \(Q=0\), since the nonvanishing streaming denominator would then force \(S_{\boldsymbol v}=0\). Conversely, a nonzero null vector of \(\mathcal D\) reconstructs a nonzero mode through the preceding expression for \(S_{\boldsymbol v}\), because substitution recovers \(Q\). The denominator is bounded away from zero for \(\operatorname{Im}\omega>0\) and real \(\boldsymbol k\). Thus the equivalence holds for finite angular measures, including atomic and continuous distributions, without axial symmetry.

To specify the extremal problem, let \(\mathcal A_{\rm g}\) be the set of all pairs of nonnegative finite measures with the prescribed grouped masses and vector fluxes, and let \(\mathcal A_{\rm sp}\) denote the corresponding set with every individual species mass and flux prescribed. Grouping maps \(\mathcal A_{\rm sp}\) into \(\mathcal A_{\rm g}\) at the corresponding summed moments. Consequently, the supremum over the individual-species domain cannot exceed the grouped supremum at the same shifted wavevector; the same ordering holds after optimization over real wavevectors. Both domains contain all finite nonnegative angular measures consistent with their specified density and flux, without a prescribed closure or angular density cap. The pressures are free to vary over their realizable sets, rather than being additional input constraints. For a completion \(F\), define \(g(F,\boldsymbol k)\) as the supremum of positive imaginary parts of the dispersion roots at that wavevector, and set it to zero in the absence of such roots. For either admissible domain \(\mathcal A\), define
\begin{equation}
 \Gamma_{\mathcal A}(\boldsymbol k)=\sup_{F\in\mathcal A}g(F,\boldsymbol k),\qquad
 \Gamma_{\mathcal A}^{\rm all}=\sup_{\boldsymbol k\in\mathbb R^3}\Gamma_{\mathcal A}(\boldsymbol k).
 \label{eq:extremal-definitions}
\end{equation}
We use \(\Gamma_{\rm all}=\Gamma_{\mathcal A_{\rm g}}^{\rm all}\) for the grouped all-wavevector problem and \(\Gamma_0=\Gamma_{\mathcal A}(0)\) with the relevant domain specified. The extremal formulation complements prescribed-closure analyses \cite{Levermore1984,Froustey2024,Kneller2025} by retaining general angular measures on the sphere. An upper bound excludes larger modal rates for every completion; an explicit growing witness supplies a lower bound on the admissible supremum. The latter establishes attainable growth within the admissible domain, rather than the growth rate of the unknown physical background. The all-wavevector supremum allows limiting sequences of wavevectors. A growing temporal eigenmode has amplitude proportional to \(\exp(\gamma t)\), with e-folding time \(1/\gamma\). These observables characterize local linear onset; general transient evolution requires a specified norm, and nonlinear conversion and time-dependent trajectories constitute distinct dynamical problems.

\section{Pointwise optimal closure-free growth bounds}
\label{sec:all}
\subsection{Growth-rate inequalities}
For real wavevectors, the streaming term in eq.~\eqref{eq:fast} contributes only to the self-adjoint part of the frequency operator. Thus a bound on temporal growth can be obtained without specifying the magnitude or orientation of the real wavevector. To isolate the source of growth, write the signed measure in its Jordan decomposition, $dG=dG_+-dG_-$. The two Jordan parts are mutually singular and are dominated by the corresponding grouped measures $dF_\pm$. The operator on their weighted $L^2$ spaces has self-adjoint diagonal blocks and opposite-adjoint off-diagonal blocks $\mu C$ and $-\mu C^\dagger$, where $C$ has kernel $1-\boldsymbol v\cdot\boldsymbol w$. This decomposition is consistent with the crossing requirement for temporal instability \cite{Dasgupta2022,Morinaga2022}. Projection of a growing eigenmode onto the two sectors gives equal squared norms and hence $\gamma\leq\mu\|C\|_2$ (appendix~\ref{app:proofs}). In particular, if either grouped mass vanishes, the signed measure is of one sign and $\Gamma_{\rm all}=0$.

For positive masses the Hilbert--Schmidt (HS) inequality gives a first-moment ceiling. Indeed, domination of the Jordan measures implies
\begin{equation}
 \|C\|_2^2\leq\|C\|_{\rm HS}^2\leq N_+N_--2\boldsymbol F_+\cdot\boldsymbol F_-+\operatorname{tr}(P_+P_-).
 \label{eq:hs-coupling}
\end{equation}
The unnormalized angular covariance is positive semidefinite (PSD), with trace fixed by the density and flux (eq.~\eqref{eq:cone}). Applying the trace inequality for PSD matrices \cite{HornJohnson2012} gives
\begin{equation}
 \operatorname{tr}(P_+P_-)\leq N_+N_--\frac{|\boldsymbol F_+\times\boldsymbol F_-|^2}{N_+N_-}.
 \label{eq:pressure-bound}
\end{equation}
Consequently,
\begin{align}
 \gamma^2&\leq\mu^2 B_\perp,\label{eq:geobound}\\
 B_\perp&=B_{\rm c}-\frac{|\boldsymbol F_+\times\boldsymbol F_-|^2}{N_+N_-},&
 B_{\rm c}&=2(N_+N_--\boldsymbol F_+\cdot\boldsymbol F_-).
 \label{eq:geometry}
\end{align}
Define $\boldsymbol a=\boldsymbol q_+$, $\boldsymbol b=\boldsymbol q_-$, $s=1-|\boldsymbol a|^2$ and $t=1-|\boldsymbol b|^2$. The dimensionless form
\begin{equation}
 \frac{B_\perp}{N_+N_-}=(1-\boldsymbol a\cdot\boldsymbol b)^2+1-|\boldsymbol a|^2|\boldsymbol b|^2
 \label{eq:normalized}
\end{equation}
shows that noncollinearity reduces the coarse ceiling while preserving nonnegativity: the cross-product term accounts for the reduced overlap of the two mean-direction contributions to the pressure tensors. A complementary estimate follows from the Schur test \cite{Schur1911}: the row and column integrals of the nonnegative kernel are bounded by $N_-+|\boldsymbol F_-|$ and $N_++|\boldsymbol F_+|$, respectively. Thus
\begin{equation}
 B_{\rm S}=(N_++|\boldsymbol F_+|)(N_-+|\boldsymbol F_-|),\qquad
 U_{\rm all}=\mu\sqrt{\min(B_\perp,B_{\rm S})}.
 \label{eq:schur}
\end{equation}
These two elementary estimates, used as reference bounds for the exact optimization, use different information about the coupling: the geometric ceiling uses its squared kernel integral, whereas the Schur ceiling uses its row and column integrals. When both fluxes vanish the latter improves the rate bound by a factor $\sqrt{2}$, since $B_\perp=2N_+N_-$ but $B_{\rm S}=N_+N_-$.

\begin{figure}[t]
 \centering
 \includegraphics[width=0.92\textwidth]{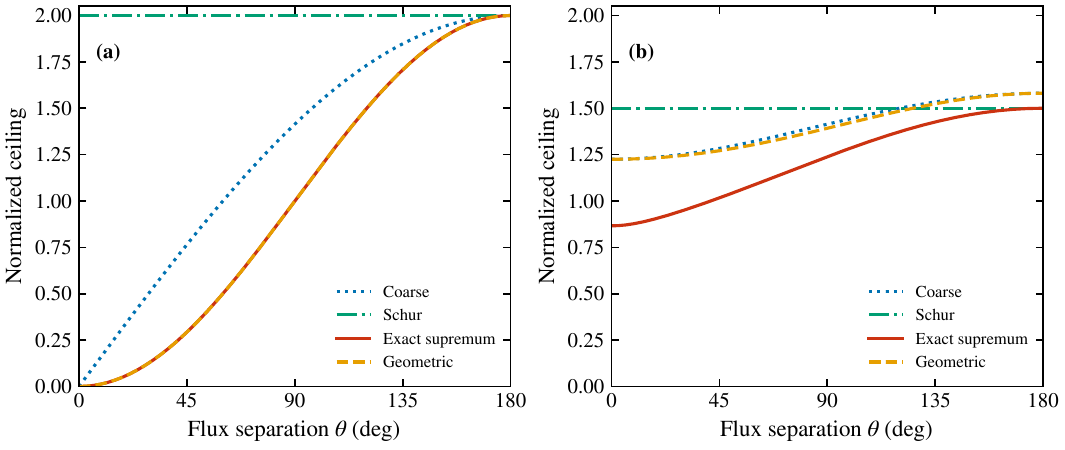}
 \caption{Normalized coarse, geometric, Schur and exact spectral-norm ceilings, each divided by $\mu\sqrt{N_+N_-}$, versus flux separation angle. (a) Pure beams, for which the exact and geometric curves coincide. (b) Flux factors of 0.5 in both sectors. All curves represent analytic bounds, not merger data.}
 \label{fig:two-beam}
\end{figure}

At the pure-beam boundary ($|\boldsymbol a|=|\boldsymbol b|=1$), eq.~\eqref{eq:fast} at $\boldsymbol k=0$ reduces to a two-direction problem with off-diagonal product $-\mu^2N_+N_-(1-\boldsymbol a\cdot\boldsymbol b)^2$. The maximum nonnegative growth rate is therefore
\begin{equation}
 \gamma_{\rm beam}=\mu\sqrt{N_+N_-}(1-\boldsymbol a\cdot\boldsymbol b).
 \label{eq:saturation}
\end{equation}
Two-beam models describe fast flavor evolution \cite{FiorilloRaffeltTwoBeam}; at the pure-beam boundary the geometric bound is saturated because the residual angular variance vanishes. Coincident beams give zero coupling. Figure~\ref{fig:two-beam} contrasts these elementary ceilings with the exact supremum derived below. For interior moments, residual angular variance necessitates a different construction to establish sharpness.

\subsection{Exact supremum and constructive sharpness}
The optimal ceiling follows by retaining the mean and fluctuation contributions to the coupling operator separately and optimizing over the admissible angular measures. For the grouped domain defined in eq.~\eqref{eq:extremal-definitions}, our central result is the following.
\begin{theorem}[Grouped unrestricted growth]\label{thm:grouped}
For finite nonnegative grouped measures on $S^2$ with prescribed positive masses and realizable vector first moments, in the frozen collisionless linear fast limit, the supremum over all compatible measures and real shifted wavevectors is
\begin{equation}
 \boxed{\Gamma_{\rm all}=\mu\sqrt{N_+N_-}\,\|H\|_2},\qquad
 H=\begin{pmatrix}
 1-\boldsymbol a\cdot\boldsymbol b&-\sqrt{t}\,\boldsymbol a^{\mathsf T}\\
 -\sqrt{s}\,\boldsymbol b&-\sqrt{st}\,I_3
 \end{pmatrix}.
 \label{eq:exact-supremum}
\end{equation}
\end{theorem}
The formula holds for $N_+N_->0$; if either mass vanishes the supremum is zero as established above. The largest singular value $\|H\|_2$ combines mean-direction coupling with the available angular fluctuations. It is an auxiliary matrix norm, whose equality to the kinetic growth supremum is established by the construction below. No angular closure, axial symmetry or finite wavevector range is assumed. The optimization is simultaneous over angular completions on $S^2$ and all real 3D wavevectors; it does not determine the sharp bound at a prescribed wavevector.

The upper bound follows directly from the decomposition of each direction into its mean and fluctuation. Normalize the two grouped measures to probability measures and let $f,g$ be real test functions of unit $L^2$ norm in the two sectors. With $u=\langle f\rangle_+$, $r=\langle g\rangle_-$, $\boldsymbol X=\langle(\boldsymbol v-\boldsymbol a)f\rangle_+/\sqrt{s}$ and $\boldsymbol Y=\langle(\boldsymbol w-\boldsymbol b)g\rangle_-/\sqrt{t}$, Cauchy--Schwarz gives $u^2+|\boldsymbol X|^2\leq1$ and $r^2+|\boldsymbol Y|^2\leq1$. These inequalities follow by subtracting the mean of each test function before applying Cauchy--Schwarz, and use $\langle|\boldsymbol v-\boldsymbol a|^2\rangle_+=s$ and the corresponding identity for $t$. The normalized grouped coupling bilinear form is exactly $(u,\boldsymbol X^{\mathsf T})H(r,\boldsymbol Y^{\mathsf T})^{\mathsf T}$, so its norm cannot exceed $\|H\|_2$. The Jordan coupling is a compression by Radon--Nikodym square-root multipliers of norm at most unity. The real and complex operator norms coincide for this real kernel. Zero variance eliminates the corresponding fluctuation components. This establishes the upper bound in eq.~\eqref{eq:exact-supremum}.

Sharpness requires constructing growing eigenmodes, not merely maximizing the cross-sector coupling. A chord through each interior mean defines a two-point probability measure with covariance $s\boldsymbol x\boldsymbol x^{\mathsf T}$ or $t\boldsymbol y\boldsymbol y^{\mathsf T}$ for unit directions $\boldsymbol x,\boldsymbol y$. In a mean-fluctuation orthonormal basis the weighted two-chord coupling becomes
\begin{equation}
 C'=E_{\boldsymbol x}^{\mathsf T}HE_{\boldsymbol y},\qquad
 E_{\boldsymbol x}(u,v)=(u,v\boldsymbol x)^{\mathsf T}.
 \label{eq:chord-compression}
\end{equation}
Selecting the chord directions parallel to the spatial components of the leading left and right singular vectors of $H$ (arbitrary directions for vanishing spatial components) gives a compressed matrix with the same spectral norm, because those singular vectors then belong to the respective embedded two-dimensional subspaces. For distinct interior means, the four endpoints are affinely independent whenever $(\boldsymbol b-\boldsymbol a)\cdot(\boldsymbol x\times\boldsymbol y)\ne0$. On these disjoint supports the cross-coupling matrix is entrywise positive, so its leading singular vectors have strictly positive components. The three independent streaming-frequency differences can therefore be chosen to make these vectors eigenvectors of their respective self-adjoint blocks at a common real frequency (appendix~\ref{app:proofs}). The opposite-adjoint coupling then gives a growth rate $\mu\sqrt{N_+N_-}\|C'\|_2$. Degenerate maximizing chords are approached by generic chords at fixed first moments. When the two interior means coincide, first choose nonparallel chord directions arbitrarily close to a maximizing pair. A compensating atom of vanishing mass fraction $\epsilon$, outside the chord plane, restores the exact first moment of a perturbed two-chord core with distinct means. The resulting five-dimensional kinetic matrix has a unit approximate eigenvector with residual $O(\sqrt{\epsilon})$. Although the streaming wavevector may diverge, its contribution is Hermitian, so the anti-Hermitian norm remains uniformly bounded. The finite-dimensional resolvent estimate in appendix~\ref{app:proofs} then guarantees an eigenvalue of the full matrix near the core eigenvalue; a small residual alone would not suffice for this nonnormal matrix. Taking $\epsilon\to0$ at fixed nonparallel chord directions, and then approaching a maximizing pair, proves the equal-mean case. With one pure mean, the other chord can be chosen to avoid that beam; three distinct sphere points are affinely independent. The two-pure-beam case follows from eq.~\eqref{eq:saturation}. The construction establishes the unrestricted supremum, including cases approached by limiting wavevectors. A physical wavelength restriction defines a nested optimization domain on which the same ceiling remains valid; sharpness on that domain is a separate extremal question. More explicitly, for a nonempty compact set $\mathcal K$ of allowed physical wavevectors, the restricted maximum is
\begin{equation}
 \Gamma_{\mathcal A}^{\mathcal K}
 =\max_{\boldsymbol K\in\mathcal K}
 \Gamma_{\mathcal A}(\boldsymbol K-\boldsymbol\Lambda-\mu\boldsymbol G_1)
 \leq \Gamma_{\rm all}.
\end{equation}
The maximum exists by the continuity established in section~\ref{sec:zero}; if positive, it is realized by a compatible measure at an allowed wavevector. For a physical wavelength band $0<\lambda_{\min}\leq\lambda\leq\lambda_{\max}<\infty$, the allowed physical wavevectors form the compact shell $2\pi/\lambda_{\max}\leq|\boldsymbol K|\leq2\pi/\lambda_{\min}$. This shell is translated in shifted coordinates, rather than generally centered at $\boldsymbol k=0$. The bound remains applicable without knowledge of the band, whereas computing a sharp band-restricted maximum requires specifying it and optimizing within it. For interior means, moment-preserving smoothing at each fixed finite witness wavevector and persistence of isolated growing roots extend the equality to smooth nonnegative densities without a common density cap. A pure mean, by contrast, requires an atomic measure.

To evaluate the supremum without a wavevector scan, put $d=1-\boldsymbol a\cdot\boldsymbol b$, $r_0=st$ and $q=|\boldsymbol a\times\boldsymbol b|^2$. Direct expansion of the characteristic polynomial of $HH^{\mathsf T}$ gives
\begin{equation}
 \det(\lambda I_4-HH^{\mathsf T})=(\lambda-r_0)
 \left[(\lambda-r_0)(\lambda^2-2d\lambda+r_0)+q\lambda^2\right].
 \label{eq:exact-polynomial}
\end{equation}
The largest root determines the squared normalized supremum. The cross-product invariant enters this polynomial because the two flux directions need not share an axis; all coefficients are invariant under a common spatial rotation. For collinear means, the polynomial factorizes and the largest root reduces to $d+|\boldsymbol a-\boldsymbol b|$. For equal means the largest root is $1-|\boldsymbol a|^2$, whereas for two pure beams it is $(1-\boldsymbol a\cdot\boldsymbol b)^2$. These are squared normalized growth ceilings. These limits explain the dependence on residual angular variance and relative flux orientation without invoking an assumed closure. Even equal nonzero means can admit growth if their angular distributions differ, while two identical pure beams cannot.

Numerical witness calculations support, but are not needed for, the analytical sharpness proof. Re-evaluation of 400 four-beam witnesses using 65-digit arithmetic gave a maximum relative shortfall from the stored supremum of $8.40\times10^{-9}$; the input moments and beam parameters retain their original numerical precision. Tests of 144 equal-mean and 240 distinct-mean configurations, including nearly degenerate cases, revealed no violation at the tested wavevectors. In three additional equal-mean sequences constructed at 110-digit precision, in numerical units with $\mu=1$, the largest wavevector norm reached $5.46\times10^{29}$ and the maximum relative shortfall at $\epsilon=10^{-28}$ was $7.43\times10^{-29}$. These sequences illustrate the limiting construction rather than establish attainment at a finite wavevector or a universal convergence exponent.

A finite-cap benchmark separates approximate attainment from the asymptotic construction. For 120 synthetic moment tuples (30 each of generic unequal, nearly equal, equal and counterstreaming means), a search over nested shifted-wavevector caps and compatible atomic profiles finds growth of at least $0.99\Gamma_{\rm all}$ in every case by a tested cap $|\widehat{\boldsymbol k}|\leq10^5$. The median of the smallest tested caps reaching the target is $10^3$ in each family. At a cap of 100 the median feasible fractions are 98.67\%, 92.76\%, 92.44\% and 98.46\%, respectively. The slower convergence for nearly equal and equal means is consistent with geometric degeneracy, but does not establish its sole cause. These feasible values are numerical lower estimates of the restricted optimum, not certified global maxima or necessary wavevector thresholds. Independent 55-digit reevaluation of the stored floating-point witnesses gives a minimum fraction 0.990701 and a maximum growth discrepancy $1.57\times10^{-13}$ in normalized units (supplement).

A boundary stress test extends the original sampling range (mean magnitudes 0.05--0.95 and mass ratios $e^{-3}$--$e^3$), including mass ratios from $10^{-10}$ to $10^{10}$ and near-boundary deficits or near-equal interpolation parameters down to $10^{-11}$. Among 80 additional synthetic cases and 40 selected merger-moment reconstructions, 110 of 120 reach 99\% by the largest tested cap $10^8$. All 40 merger cases reach this threshold by $10^4$. These counts use 65-digit reevaluations of rounded witness inputs; moment and cap constraints are satisfied to numerical precision, not certified by interval arithmetic. The 99\% threshold remains unresolved within the tested caps in ten cases, including six near-pure equal-mean cases. The variation in sampled convergence scales motivates configuration-dependent finite-cap analysis; the benchmark does not determine uniform convergence (supplement).

A sharp universal comparison with the elementary combined baseline follows directly from the exact norm. Write $A=|\boldsymbol a|^2$, $B=|\boldsymbol b|^2$, and $G^2=B_\perp/(N_+N_-)=d^2+1-AB$. The squared norm of $H$ is at least the average of the squared norms of its first row and first column, $d^2+(tA+sB)/2$. Subtracting $G^2/2$ from this average gives $(|\boldsymbol a-\boldsymbol b|^2-|\boldsymbol a\times\boldsymbol b|^2)/2\geq0$, since $|\boldsymbol a\times(\boldsymbol b-\boldsymbol a)|\leq|\boldsymbol b-\boldsymbol a|$. Therefore
\begin{corollary}[Sharp universal reduction]\label{cor:reduction}
\begin{equation}
 \frac{U_{\rm all}}{\sqrt{2}}\leq\Gamma_{\rm all}\leq U_{\rm all}.
 \label{eq:universal-reduction}
\end{equation}
\end{corollary}
For a positive baseline, the relative reduction cannot exceed $1-1/\sqrt{2}\simeq29.2893\%$. The lower bound in eq.~\eqref{eq:universal-reduction} is saturated for $\boldsymbol a=\boldsymbol b$ with $1/3\leq|\boldsymbol a|<1$, for which the geometric baseline is the smaller elementary estimate. Zero baselines are excluded from relative comparisons. This analytical result explains the limiting reduction observed in the merger sample; it compares only the two elementary baselines in eq.~\eqref{eq:schur}, not arbitrary previously published bounds.

For a fixed background, the same ceiling also bounds the logarithmic norm of the time-evolution generator $-iM$, where $M$ is the frequency operator in eq.~\eqref{eq:fast}, in the Jordan-sector weighted $L^2$ norm: the Hermitian part of $-iM$ has norm $\mu\|C\|_2\leq\Gamma_{\rm all}$. Integrating the resulting differential norm inequality gives $\|S(T)\|\leq e^{\Gamma_{\rm all}T}\|S(0)\|$ for $T\geq0$. This operator-norm statement concerns linear evolution in the specified weighted norm, complementing the modal supremum.

Equation~\eqref{eq:exact-supremum} is no larger than either elementary ceiling because those ceilings hold uniformly on the same admissible domain. The inclusion of each individual-species domain in the grouped domain transfers the grouped ceiling to that restricted domain as an upper bound; exactness there requires a separate sharpness construction. The ceiling provides uniform exclusion of larger rates, while realizability for a specified background or wavevector is a separate question. This distinction in moment-based stability analyses \cite{JohnsNagakura2021,Froustey2024,Kneller2025} motivates the physically realizable restricted-domain bounds in section~\ref{sec:zero}.

\section{Species-resolved growth bounds}
\label{sec:zero}
\subsection{Species-constrained zero-mode growth}
At the shifted zero mode ($\boldsymbol k=0$), the angular denominator in eq.~\eqref{eq:dispersion-general} is independent of direction. Consequently, the dispersion relation depends only on the moments through second order, as in the zero-mode construction of refs.~\cite{Dasgupta2018,Johns2020,Richers2022,Tsuzurugi2026}. With $a=-G_0$, $\boldsymbol g=\boldsymbol G_1$ and $D=G_2$, integration of eq.~\eqref{eq:fast} yields
\begin{equation}
 \frac{\omega}{\mu}\begin{pmatrix}A\\\boldsymbol B\end{pmatrix}
 =L_0\begin{pmatrix}A\\\boldsymbol B\end{pmatrix},\qquad
 L_0=\begin{pmatrix}a&\boldsymbol g^{\mathsf T}\\-\boldsymbol g&D\end{pmatrix},
 \label{eq:zero-mode}
\end{equation}
where $(A,\boldsymbol B^{\mathsf T})^{\mathsf T}=Q$. Instead of selecting a pressure through a specified closure \cite{Levermore1984,Froustey2024,Kneller2025,Froustey2026}, we optimize over the entire physically admissible domain of $D$. This separates moment-imposed constraints from closure-specific choices.
For each nonzero species or grouped sector $i$, the exact pressure domain is
\begin{equation}
 P_i=A_i+X_i,\quad A_i=\boldsymbol F_i\boldsymbol F_i^{\mathsf T}/N_i,
 \quad X_i\succeq0,\quad \operatorname{tr}X_i=r_i=N_i-|\boldsymbol F_i|^2/N_i.
 \label{eq:cone}
\end{equation}
The covariance condition is necessary, while the spherical moment decomposition in appendix~\ref{app:proofs} establishes sufficiency \cite{SturmZhang2003,BayerTeichmann2006}. Zero-mass species are omitted. If $r_i=0$, the distribution is a single beam because the variance vanishes.
For the independent-species (IS) domain, sum over the individual species; for the grouped domain, sum over the two grouped sectors. In the common-heavy (CH) domain, use only the electron pair after cancellation of identical heavy measures. With $\sigma_i=\pm1$ denoting the signs in eq.~\eqref{eq:grouped-measures}, define $B=\sum_i\sigma_i A_i$ and $R_\pm=\sum_{\sigma_i=\pm1}r_i$. The exact signed pressure domain is
\begin{equation}
 D=B+T,\qquad T=T^{\mathsf T},\qquad
 \operatorname{tr}T=R_+-R_-,\qquad \|T\|_*\le R_++R_-,
 \label{eq:signed-pressure}
\end{equation}
where $\|T\|_*$ is the sum of absolute eigenvalues. Indeed, the residuals for each sign sum to an arbitrary PSD tensor with trace $R_\pm$, because any such tensor can be distributed in proportion to the individual $r_i$. Conversely, writing $T=T_+-T_-$ in spectral parts, the nuclear-norm and trace conditions imply $q=R_+-\operatorname{tr}T_+=R_--\operatorname{tr}T_-\ge0$. Adding the same PSD tensor of trace $q$ to both spectral parts reconstructs the two residuals. Thus the domain is compact and has at most five independent real coordinates, and every tensor in it has a physical species-wise realization.

Grouping removes constraints associated with the separate species fluxes: for each sign, the sum of $A_i$ exceeds the grouped $A_\pm$ by $\sum_i N_i(\boldsymbol F_i/N_i-\boldsymbol q_\pm)(\boldsymbol F_i/N_i-\boldsymbol q_\pm)^{\mathsf T}\succeq0$. The trace of this difference is precisely the reduction in available residual trace when individual species are resolved. Therefore the species-compatible pressure domain is contained in the grouped pressure domain, strictly when this between-species variance is nonzero, although the corresponding growth supremum need not decrease strictly. To see strict domain inclusion, the width of the signed pressure domain under the linear functional $D\mapsto\boldsymbol n^{\mathsf T}D\boldsymbol n$ for any unit $\boldsymbol n$ is $R_++R_-$: the extrema of each PSD residual action are zero and its trace. The grouped residual trace sum is larger by the total between-species variance whenever that variance is nonzero. When the heavy-flavor moments coincide, a common heavy angular distribution is an additional assumption, not a consequence of moment equality; cancellation then leaves only the electron sectors. The resulting domain is contained in the IS domain. The full tensor domain used here permits non-axisymmetric pressures and separate species constraints; no axial restriction is imposed. This distinction matters because different completions of identical low-order moments can yield different stability conclusions \cite{JohnsNagakura2021,Tsuzurugi2026}.

\paragraph{Exact CH unrestricted supremum.} When the two heavy-flavor angular measures are identical and their prescribed moments are realizable, they cancel from the signed measure. Every compatible electron pair extends to a CH completion by choosing any one feasible common heavy measure. Conversely, every such completion restricts to an electron pair. For positive electron-sector masses, applying theorem~\ref{thm:grouped} to that pair gives
\begin{equation}
 \Gamma_{\rm CH}^{\rm all}=\mu\sqrt{N_{\nu_e}N_{\bar\nu_e}}\,\|H_e\|_2,
 \label{eq:ch-exact}
\end{equation}
where $H_e$ is the matrix in eq.~\eqref{eq:exact-supremum} formed from electron-sector means and variances. A vanishing electron mass gives zero growth. This is an unrestricted supremum, not a fixed-mode maximum. Equality of heavy moments alone is insufficient. For the equal-heavy-moment inputs, the CH domain is contained in the IS domain, itself contained in the grouped domain.

For the IS domain, omit zero-mass species and let $\boldsymbol a_i=\boldsymbol F_i/N_i$ and $s_i=1-|\boldsymbol a_i|^2$. For $s_i=0$ the fluctuation coordinates vanish. Assemble the positive-to-negative blocks
\begin{equation}
 H_{ij}=\sqrt{N_iN_j}\begin{pmatrix}
 1-\boldsymbol a_i\cdot\boldsymbol a_j&-\sqrt{s_j}\boldsymbol a_i^{\mathsf T}\\
 -\sqrt{s_i}\boldsymbol a_j&-\sqrt{s_is_j}I_3
 \end{pmatrix}.
\end{equation}
The direct sum of the mean--fluctuation contractions used in theorem~\ref{thm:grouped} factors the species cross-coupling through this block matrix $H_{\rm sp}$. To pass to the Jordan sectors, let $\rho_\pm=dG_\pm/dF_\pm$, with $0\leq\rho_\pm\leq1$. The map from a Jordan-sector function $f$ to the same function multiplied by $\rho_\pm$ on each constituent species is a contraction, since $\int |f|^2\rho_\pm^2\,dF_\pm\leq\int |f|^2\,dG_\pm$. Applying these maps on the two sides of the species kernel recovers the Jordan cross-coupling. Hence $\Gamma_{\mathcal A}(\boldsymbol k)\leq\mu\|H_{\rm sp}\|_2$ for $\mathcal A=\mathcal A_{\rm sp}$ or its common-heavy subset and every real shifted wavevector. Independent-species sharpness is not established. The supplement details the numerical norm enclosure and other certification inequalities.

In the following zero-mode bounds, $B$ and $R_\pm$ refer to the chosen domain as specified above. For a nonreal eigenvalue $\lambda=\omega/\mu$ of $L_0$, the modulus of the scalar eigenvector component equals the Euclidean norm of its vector component, as follows from the imaginary parts of the two block equations. Normalize the eigenvector to $(1,\boldsymbol y^{\mathsf T})^{\mathsf T}$ with $\|\boldsymbol y\|=1$. Projection gives
\begin{equation}
 |\lambda-a|\le |\boldsymbol g|,\qquad 2\operatorname{Re}\lambda=a+\boldsymbol y^\dagger D\boldsymbol y.
 \label{eq:projection}
\end{equation}
The variational principle \cite{HornJohnson2012} and $0\preceq X_i\preceq r_i I_3$ imply
\begin{equation}
 \mathcal I=[\lambda_{\min}(B)-R_-,\lambda_{\max}(B)+R_+].
 \label{eq:interval}
\end{equation}
Setting $\delta=\operatorname{dist}(a,\mathcal I)$ gives the detuning bound
\begin{equation}
 \Gamma_0\le U_0=\min\left(U_{\rm all},\mu\sqrt{\max(0,|\boldsymbol g|^2-\delta^2/4)}\right).
 \label{eq:upper}
\end{equation}
The exact grouped ceiling in eq.~\eqref{eq:exact-supremum} may replace the elementary $U_{\rm all}$ of eq.~\eqref{eq:schur}. The correction arises from the separation between the scalar density entry and the accessible pressure spectrum: their separation forces the real part of a growing eigenfrequency away from the scalar entry and reduces the allowed imaginary part. For $\boldsymbol g=0$, $L_0$ is symmetric and growth vanishes.

For nonzero $\boldsymbol g$, set $\boldsymbol u=\boldsymbol g/|\boldsymbol g|$. The exact set of $D\boldsymbol u$ is a ball centered at $B\boldsymbol u+(R_+-R_-)\boldsymbol u/2$ with radius $(R_++R_-)/2$ (appendix~\ref{app:proofs}). The aligned witness therefore exists whenever
\begin{equation}
 |d\boldsymbol u-B\boldsymbol u-(R_+-R_-)\boldsymbol u/2|\le (R_++R_-)/2.
 \label{eq:ball}
\end{equation}
Choosing the feasible $d_*$ nearest $a$ yields
\begin{equation}
 L_{\rm al}=\mu\sqrt{\max(0,|\boldsymbol g|^2-(d_*-a)^2/4)}.
 \label{eq:aligned}
\end{equation}
If the line of candidate vectors $d\boldsymbol u$ does not intersect the ball, the aligned construction supplies no positive lower bound. In particular, $\Gamma_0=\mu|\boldsymbol g|$ if and only if eq.~\eqref{eq:ball} holds at $d=a$: equality in the anti-Hermitian Rayleigh bound requires the eigenvector $(1,i\boldsymbol u^{\mathsf T})^{\mathsf T}$, and substitution into $L_0$ gives exactly $D\boldsymbol u=a\boldsymbol u$. This explains why flux-ceiling saturation can be tested without angular reconstruction.
For $\boldsymbol g\ne0$ and nonsaturated inputs ($\Gamma_0<\mu|\boldsymbol g|$), the maximum can further be reduced to
\begin{equation}
 \Gamma_0=\max_{\boldsymbol x,\boldsymbol y\in S^2}
 \gamma_0(B+R_+\boldsymbol x\boldsymbol x^{\mathsf T}-R_-\boldsymbol y\boldsymbol y^{\mathsf T}),
 \label{eq:rank-one-optimum}
\end{equation}
where $\gamma_0(D)=\mu\max_{\lambda\in\operatorname{spec}L_0}\operatorname{Im}\lambda$. The reduction follows from the algebraic simplicity of the growing eigenvalue in the index-one indefinite metric and the first variation of its imaginary part. The derivative either selects simple extreme eigenvectors of the pressure gradient or permits a rank-one replacement that preserves the growing eigenpair (appendix~\ref{app:physical}). If the maximum is zero, every feasible completion has zero growth. The rank-one reduction gives an exact four-angular-coordinate optimization in the nonsaturated domain; numerical global optimality is assessed separately through certified enclosures. Feasible tensors bound the maximum from below; the spectral bounds above and the similarity-transformation bounds in the reproducibility material bound it from above. The resulting interval encloses the maximum over admissible pressure tensors.

The saturation condition is separate from the rank-one reduction. For rank-one residuals the attainable signed action on $\boldsymbol u$ occupies a spherical shell, which can be smaller than the full ball in eq.~\eqref{eq:ball}: the inner radius is $|R_+-R_-|/2$ and the outer radius is $(R_++R_-)/2$, with the same center. Thus a saturating target inside the inner radius requires higher-rank residuals. In an independent numerical test of 32 synthetic and transport-derived cases, the largest absolute difference between the full PSD and rank-one optimized growth rates in the 20 nonsaturated cases was $3.06\times10^{-14}$ in the eigenvalues of $L_0$ (using the test input density units). A saturated synthetic case instead yielded $0.938840$ for the full PSD search and $0.925109$ for the rank-one search; its target distance $0.242255$ lies below the inner radius $0.442990$. The shell geometry, not the numerical search alone, excludes rank-one saturation in this case. The searches corroborate the analytical reduction but do not certify global numerical optimality.

\subsection{Growth bounds at nonzero wavevectors}
At a nonzero shifted wavevector, the streaming denominator retains directional information that a finite pressure tensor cannot generally determine. We retain the full sphere and independent vector-flux constraints, rather than reducing the response to an axial angular variable. Fix a growing root $\omega$ and a nonzero null vector $Q$ of eq.~\eqref{eq:dispersion-general}. Define the continuous complex four-vector
\begin{equation}
 \phi(\boldsymbol v)=\frac{u(\boldsymbol v)[u(\boldsymbol v)^{\mathsf T}JQ]}{\omega-\boldsymbol k\cdot\boldsymbol v}.
 \label{eq:phi-response}
\end{equation}
For each normalized species measure, preserving the expectations of $(\boldsymbol v,\operatorname{Re}\phi,\operatorname{Im}\phi)$ preserves the prescribed flux and the action of the dispersion matrix on $Q$. The eleven real coordinates satisfy two independent real affine relations (the real and imaginary parts of the identity) obtained from $\omega\phi_0-\boldsymbol k\cdot\boldsymbol\phi=u^{\mathsf T}JQ$. The relations are independent because $\operatorname{Im}\omega>0$: the real and imaginary coefficients on the complex scalar $\phi_0$ form an invertible real two-by-two matrix. The joint flux--response coordinates thus have affine dimension at most nine. Carath\'eodory's convex-hull theorem \cite{Rockafellar1970,Schmudgen2017} therefore gives a representation with at most ten atoms per nonzero species. The masses are restored by scaling the weights. This sufficient support bound preserves each specified growing root without requiring axial symmetry; it is not a claim of minimal support. For a CH completion the canceled measures can be replaced by a single shared feasible measure. Conversely, every atomic system with nonnegative weights and the prescribed moments is an admissible completion. At fixed $\boldsymbol k$, compactness of the measure domain and continuity of the dispersion integrals away from the real axis ensure attainment if the supremum is positive (appendix~\ref{app:physical}). Thus a positive optimum can be attained with at most ten atoms per nonzero species, but a restricted chord search need not attain it.

A directional ceiling can be constructed without solving the resulting finite-dimensional nonconvex optimization. Write $z=\omega/\mu$, $\boldsymbol\ell=\boldsymbol k/\mu$, $\eta=\operatorname{Im}z$, and choose a real $c$. The sums below omit zero-mass species, and $M=\sum_i N_i$ denotes the total mass. Integrating the mode equation gives $( (z-c)I_4-L_0)Q=E Q$, with
\begin{equation}
 \|E\|_2\le 2J_1/\eta,\qquad
 J_1=\sum_i N_i\sqrt{(\boldsymbol\ell\cdot\boldsymbol F_i/N_i-c)^2+|\boldsymbol\ell|^2r_i/N_i}.
 \label{eq:directional-residual}
\end{equation}
The estimate follows from $\|uu^{\mathsf T}J\|_2=2$, the denominator bound $|z-\boldsymbol\ell\cdot\boldsymbol v|\ge\eta$, and the Cauchy--Schwarz inequality for the covariance. It measures both directional mean streaming and the maximum unresolved angular dispersion. Taking the imaginary part of the projected equation yields
\begin{equation}
 \eta\le\frac{|\boldsymbol g|+\sqrt{|\boldsymbol g|^2+8J_1}}{2}.
 \label{eq:directional-upper}
\end{equation}
A second enclosure uses any zero-mode ceiling $u_0=U_0/\mu$: for $\eta>u_0$,
\begin{equation}
 \eta^3(\eta^2-u_0^2)\le 2J_1 (|\boldsymbol\ell|+|c|+4M)^3.
 \label{eq:directional-det}
\end{equation}
Indeed the zero-mode matrix is self-adjoint in an indefinite metric of index one, so at most one nonreal conjugate pair occurs. Its characteristic factors give $|\det[(z-c)I-L_0]|\ge\eta^2(\eta^2-u_0^2)$; the other three singular values are bounded by $|\boldsymbol\ell|+|c|+4M$. Combining the resulting least-singular-value bound with eq.~\eqref{eq:directional-residual} proves the inequality. Its left-hand side is increasing above $u_0$, so the unique positive-threshold endpoint (or $u_0$ if $J_1=0$) is a valid upper bound. For $c=O(|\boldsymbol\ell|)$ the resulting upper endpoint tends to $u_0$ as $\boldsymbol k\to0$; this is the chosen zero-mode ceiling, not necessarily the exact zero-mode optimum. Taking the minimum of this estimate, the all-wavevector ceiling and the other directional bounds in the numerical material preserves validity, since each is uniform over the admissible domain. Lower endpoints are supplied by explicit moment-preserving beam configurations and growing-root certificates, not by assuming the upper bound is attained. The exact function $\Gamma_{\mathcal A}(\boldsymbol k)$ is continuous at zero and elsewhere by compactness and persistence of isolated growing roots, but finite-resolution numerical enclosures can retain nonzero widths. Thus neither a zero lower endpoint nor a positive upper endpoint determines whether the unknown physical distribution is stable.

The prescribed-wavevector brackets can be refined by improving feasible witnesses while retaining certified upper endpoints. The targeted bracket-refinement study in section~\ref{sec:merger-growth} uses this strategy; it does not introduce a stronger global upper-bound algorithm. A small numerical residual alone is not a lower-endpoint certificate.

\section{Applications to neutron-star mergers}
\label{sec:mergers}
\subsection{Transport data and numerical methods}
We use the public radiation moments and local PIC outputs from Emu associated with ref.~\cite{Richers2024,RichersData2024}. The 3 and 7 ms ensembles originate from the same M1-NuLib calculation at refinement level 1 \cite{Foucart2024}; the 5 ms ensemble comes from the distinct M1-NuLib-2016 calculation at level 0 \cite{Foucart2016}. The archived Emu ensembles satisfy the reconstructed-crossing and saturation criteria used in the source study; their statistics apply to those ensembles rather than the entire remnant. The complementary Spectral Einstein Code (SpEC) level-0 slice at $y=-0.628\,\mathrm{km}$ retains 50,652 of 65,536 positions with available, finite, positive and realizable input moments, irrespective of the reconstructed crossing label. Table~\ref{tab:datasets} summarizes the samples. The entries represent local radiation states, not independent merger realizations. In particular, counts on the retained slice are not volume-weighted estimates of the remnant. Moment-based flavor calculations on merger backgrounds have previously been performed using specified classical and quantum closures \cite{Grohs2023,Froustey2024,Kneller2025,Froustey2025ME}; here the moments define an admissible set rather than a unique angular background.

\begin{table}[t]
\centering\small
\caption{Transport samples used in the analysis. RL denotes refinement level. Counts refer to retained local states, not independent merger realizations. The 3 and 7 ms ensembles are derived from the same simulation; the SpEC slice shares the 7 ms background.}
\label{tab:datasets}
\begin{tabular}{llrr}\toprule
Sample & Geometry & RL & States\\\midrule
M1-NuLib, 3 ms & Emu local states & 1 & 9,199\\
M1-NuLib-2016, 5 ms & Emu local states & 0 & 7,579\\
M1-NuLib, 7 ms & Emu local states & 1 & 7,849\\
SpEC slice, 7 ms & Near-meridional plane & 0 & 50,652\\\midrule
Total & & & 75,279\\\bottomrule
\end{tabular}
\end{table}

The sectors are $\nu_e+\bar\nu_x$ and $\bar\nu_e+\nu_x$. In the slice, the total heavy-lepton moments are divided by four, consistent with the source convention \cite{Richers2024,RichersData2024}. Identical heavy-species moments do not enforce identical angular measures; we therefore distinguish the independent-species and CH domains of section~\ref{sec:zero}. We normalize frequency and shifted wavevector by $\mu\sqrt{N_+N_-}$ and use the nominal weak-interaction conversion given in appendix~\ref{app:numerics} for dimensional rates. Exact rational polynomial tests bracket the squared spectral norm in eq.~\eqref{eq:exact-supremum}; the maximum relative interval width over all states is $1.743\times10^{-10}$. These certificates quantify arithmetic uncertainty for the stored moments, rather than physical uncertainty in the underlying transport model.

For species-compatible zero modes we construct feasible pressures and bound the spectrum on the residual domain of eq.~\eqref{eq:signed-pressure}, using the rank-one reduction when applicable. Outward-rounded arithmetic encloses the upper estimates and growing-root disks certify lower endpoints by Rouch\'e's theorem. We use analogous upper and lower certificates at prescribed nonzero wavevectors, where atomic witnesses preserve the input moments. We report relative bracket widths as $(U-L)/U$ for $U>0$; zero lower endpoints are not evidence of stability. For specified smooth profiles, we reconstruct the species maximum-entropy (ME) distributions (eq.~\eqref{eq:me}) and evaluate the kinetic dispersion relation (eq.~\eqref{eq:dispersion-general}) \cite{Minerbo1978,Izaguirre2017,Richers2024}. Independent angular-space eigenvalue and tensor-response calculations cross-check the dispersion-relation roots for the verification cases. Such reconstructions test the implications of a closure, not independent angle-resolved transport; the distinction matters because low moments do not uniquely determine the angular crossing structure \cite{JohnsNagakura2021,NagakuraJohns2021,Richers2022,Tsuzurugi2026}.

For an additional reconstructed kinetic benchmark, 50 states per dataset were selected by stratification (Emu quintiles of the archived rate-to-ceiling ratio and SpEC dimensional-ceiling quintiles). Each of two species domains was sampled with 32 chord profiles and one five-atom ME pressure-matched surrogate at 54 common normalized shifted wavevectors, giving 712,800 matrix evaluations. The surrogate matches pressure, not the continuous ME dispersion at nonzero wavevector. Original angle-resolved transport profiles and the wavevectors associated with the archived rates are not available in the published input field list; consequently the comparison is not a matched transport validation.

\subsection{Growth-rate bounds and closure dependence}\label{sec:merger-growth}
\begin{figure}[t]
\centering\includegraphics[width=.88\textwidth]{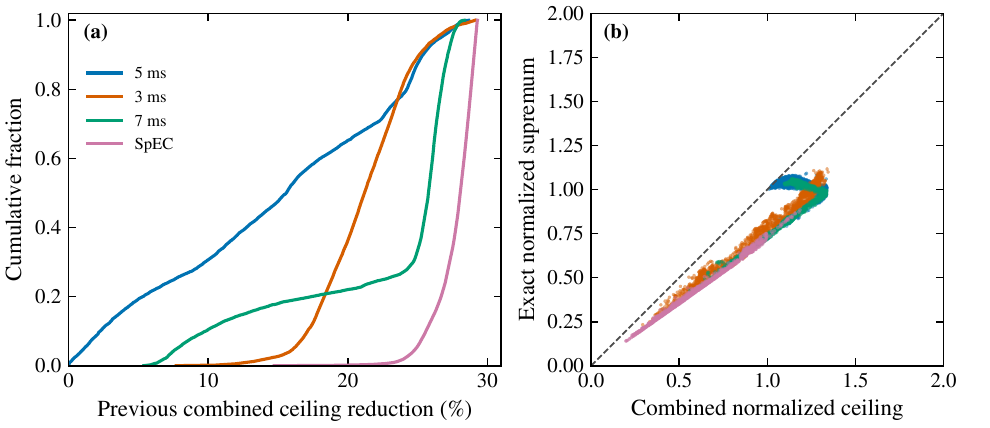}
\caption{(a) Empirical cumulative distribution of the percentage reduction from the combined geometric--Schur ceiling. (b) Exact normalized supremum versus the combined geometric--Schur ceiling, both divided by $\mu\sqrt{N_+N_-}$. The diagonal indicates equality.}
\label{fig:pointwise-data}
\end{figure}

The exact grouped supremum is smaller than the combined geometric--Schur ceiling at every stored state because the operator norm retains coupling information lost in integral or row--column estimates. The reduction quantifies the additional rate interval excluded at fixed moments. Across the sampled moment tuples (table~\ref{tab:pointwise-reduction}, figure~\ref{fig:pointwise-data}), the reduction reaches 29.29\% in the SpEC sample. The sample medians range from 15.59\% in the 5 ms ensemble to 28.07\% in the SpEC slice, showing that the reductions are not confined to the extrema. In figure~\ref{fig:pointwise-data}(b), the normalized rates isolate the angular moment geometry from the dimensional density scale. For a candidate rate $\gamma_*$ an additional exclusion occurs when
\begin{equation}
 U_{\rm opt}<\gamma_*\leq U_{\rm prior},\qquad U_{\rm prior}=\mu\sqrt{\min(B_\perp,B_{\rm S})}.
 \label{eq:screen}
\end{equation}
Here $U_{\rm opt}=\Gamma_{\rm all}$ denotes the exact grouped ceiling. For numerical classification we use outward enclosures: the upper endpoint of the exact ceiling must lie below the candidate rate, and the lower endpoint of the prior ceiling must be at least that rate to certify an additional exclusion. This criterion provides uniform rate exclusion over the admissible angular distributions and real wavevectors; uniform modal stability over the admissible domain requires exclusion of all positive rates. For a growing temporal eigenmode, the e-folding time satisfies $\tau_{\rm grow}=1/\gamma\geq 1/U_{\rm opt}$ when $U_{\rm opt}>0$. Thus $U_{\rm opt}T<m$ excludes $m$ or more modal e-folds during an assumed interval $T$ in the frozen collisionless linear background. The reverse inequality is only a necessary condition for such growth. This modal screen does not bound general nonmodal transient amplification. The criterion can therefore be applied before angular reconstruction or kinetic calculations.
\begin{table}[t]
\centering\small
\caption{Percentage reduction $100(1-U_{\rm opt}/U_{\rm prior})$ relative to the earlier combined geometric--Schur ceiling. }
\label{tab:pointwise-reduction}
\begin{tabular}{lrr}\toprule
Sample & Median (\%) & Maximum (\%)\\\midrule
M1-NuLib, 3 ms & 21.20 & 29.12\\
M1-NuLib-2016, 5 ms & 15.59 & 28.67\\
M1-NuLib, 7 ms & 25.78 & 28.35\\
SpEC slice, 7 ms & 28.07 & 29.29\\\bottomrule
\end{tabular}
\end{table}
\begin{figure}[t]
\centering\includegraphics[width=.9\textwidth]{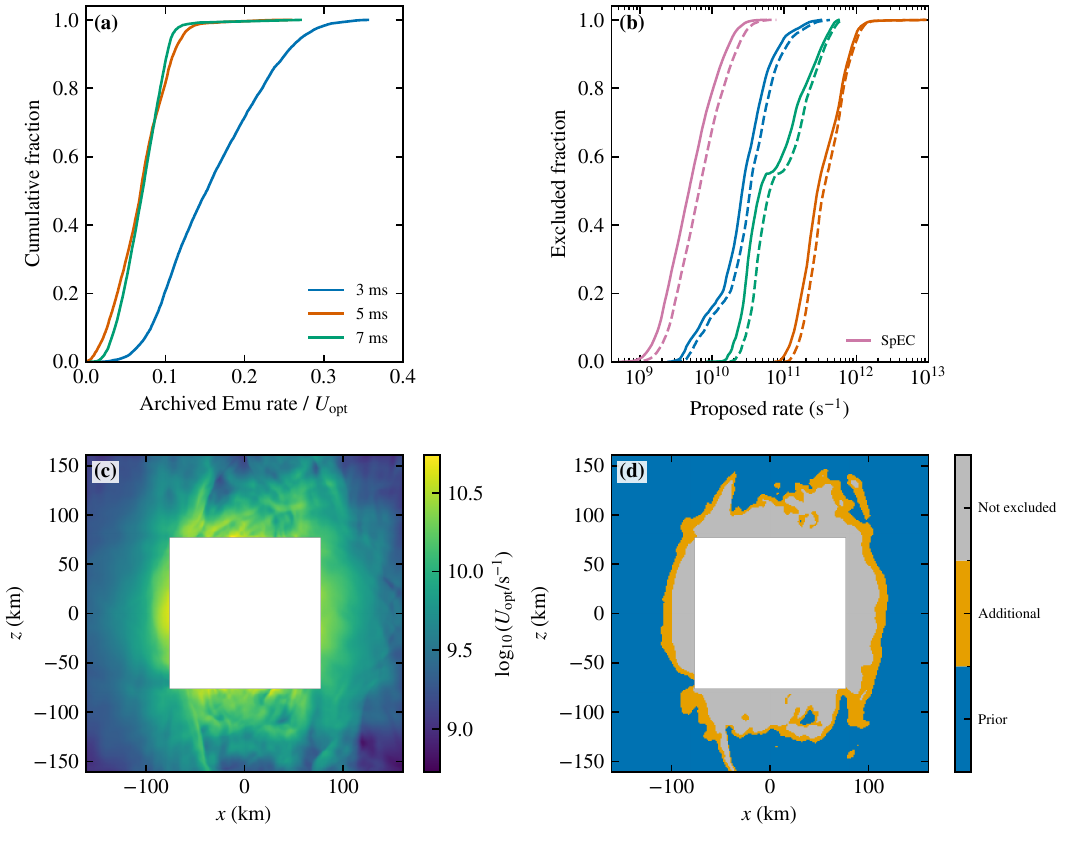}
\caption{(a) Archived Emu rates divided by the exact ceiling; (b) rate-exclusion fractions for the exact (solid) and prior combined (dashed) bounds, with dataset colors as in (a) and SpEC in magenta; (c) nominal growth-rate ceiling on the SpEC slice; (d) exclusion classifications at $10^{10}\,\mathrm{s}^{-1}$. The color scale in (c) is $\log_{10}(U_{\rm opt}/\mathrm{s}^{-1})$. In (d), prior denotes rates excluded by both ceilings, additional denotes rates excluded only by the exact ceiling, and not excluded denotes rates not ruled out by either. Blank cells are unavailable or excluded input positions.}
\label{fig:merger-screen}
\end{figure}

The dimensional comparison in figure~\ref{fig:merger-screen} quantifies the gain in rate-exclusion capability: at $10^{10}\,\mathrm{s}^{-1}$ the number of excluded SpEC entries rises from 34,596 to 40,075, an additional 5,479 cells. At $10^9\,\mathrm{s}^{-1}$ the corresponding counts are 55 and 509. Relative to the 50,652 retained positions, the additional exclusions represent 10.82 and 0.90 percentage points, respectively. The additional exclusions depend on the rate threshold: only cells whose two ceilings straddle the candidate rate contribute to the gain, as specified by eq.~\eqref{eq:screen}. The threshold $10^{10}\,\mathrm{s}^{-1}$ corresponds to one e-fold in $0.1\,\mathrm{ns}$, a timescale motivated by instability estimates in postmerger disk simulations \cite{LiSiegel2021}. We examine seven prescribed durations ($0.01$, $0.03$, $0.1$, $0.3$, $1$, $3$, and $10\,\mathrm{ns}$) and three target numbers of modal e-folds ($m=1,5,10$). All 1,580,859 state--criterion comparisons are resolved using rational enclosures of both ceilings and nominal conversion constants. For one e-fold in $0.3\,\mathrm{ns}$, the number of SpEC exclusions increases from 10,681 to 17,526; for five e-folds in $1\,\mathrm{ns}$, it increases from 19,228 to 26,574. The latter gain of 7,346 cells is the largest among the original 21 tested SpEC criteria, corresponding to 14.50 percentage points of the retained slice. The two parameters enter the screen through their ratio $m/T$; varying them therefore probes different portions of the same distribution of admissible rate intervals. The median lower limits on the modal e-folding time are $0.03834$, $0.003467$, $0.02181$, and $0.21106\,\mathrm{ns}$ in the 3, 5 and 7 ms ensembles and the SpEC slice, respectively. Additional distributions and comparison details are given in Supplemental Material, section S2.

Spatial variations arise because the physical ceiling contains the local density product as well as the dimensionless spectral norm; a map of the flux geometry alone cannot determine the dimensional rate. Writing $U_{\rm opt}=\mu\sqrt{N_+N_-}\,\eta$ with $\eta=\|H\|_2$, the variance of $\log(U_{\rm opt}/U_{\rm ref})$, with fixed reference rate $U_{\rm ref}>0$, separates into the variances of $\log(\mu\sqrt{N_+N_-}/U_{\rm ref})$ and $\log\eta$ plus twice their covariance. In the retained SpEC slice these terms, divided by the total variance, are $0.888$, $0.193$, and $-0.081$, respectively. The density scale dominates this descriptive decomposition, while the angular geometry and its covariance with density remain relevant. The negative covariance term quantifies the partial statistical offset between the two logarithmic factors across the retained slice.

None of the 24,627 archived Emu rates exceeds the exact ceiling. Their median ratios to the ceiling are 0.152, 0.069 and 0.072 for the 3, 5 and 7 ms samples. Ratios below unity are consistent with the larger admissible domain of the supremum, whereas the archived evolutions use specified angular profiles and a finite periodic domain \cite{RichersEmu2021,Richers2024}. The rate-to-ceiling comparison reflects the freedom to vary the angular completion and wavevector in the extremal problem; it does not measure closure or reconstruction error. Agreement with an upper ceiling is a consistency check, not a validation of a predicted growth rate; a matched comparison would require the original angular distributions, wavevectors and comparable linear growth diagnostics.

In the retained SpEC slice, the absorption proxy is the larger of the archived $\nu_e$ and $\bar\nu_e$ absorption rates. In every retained cell, $U_{\rm opt}$ is at least 100 times this proxy. The median ratio is $6.75\times10^7$. All 253,260 state--proxy comparisons for the five tested multiples are resolved arithmetically, with no rate exclusions at those multiples. The comparison is between a collisionless upper ceiling and an absorption scale, not between realized growth and damping rates. Actual competition between growth, attenuation and advection involves the realized rate, the collision operator and local residence times \cite{Urquilla2026,Froustey2026}. The parametric duration screen instead quantifies exclusions of specified modal amplification in the frozen collisionless model.

\begin{figure}[t]
\centering\includegraphics[width=.88\textwidth]{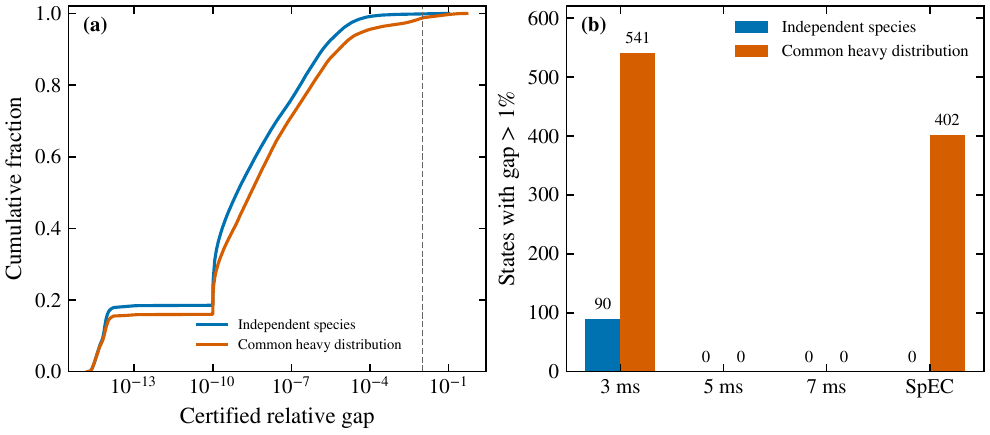}
\caption{(a) Empirical cumulative distribution of certified relative zero-mode gaps for IS and CH assumptions; the vertical dashed line marks the 1\% target. (b) Counts exceeding a 1\% gap by sample. The relative gap is $(U-L)/U$ for $U>0$.}
\label{fig:species}
\end{figure}
The species-compatible zero-mode results (figure~\ref{fig:species}) distinguish the information carried by individual fluxes from that carried by their sums. The residual trace of a grouped measure includes the nonnegative between-species variance; resolving the species removes that freely assignable portion of the variance. Imposing a common heavy distribution further removes independent signed pressure contributions. Consequently the admissible domains are nested and their exact suprema cannot increase when the constraints are strengthened. The numerical brackets in the two domains need not have the same relative width, because a feasible witness is only one admissible pressure and a spectral upper estimate need not be attainable. Analytical saturation of the zero-mode flux ceiling $\mu|\boldsymbol g|$ is certified in 13,897 independent-species and 12,001 common-heavy states, establishing the exact maximum in each of those domains. The relative gap is at most 1\% in 75,189 and 74,336 states, respectively; the remaining 90 and 943 states have larger gaps (maximum 9.714\% and 49.775\%). These counts correspond to 99.88\% and 98.75\% of states, respectively (table~\ref{tab:optimization}, figure~\ref{fig:species}). The CH domain has a broader tail of relative enclosure widths.

\begin{figure}[t]
\centering\includegraphics[width=.85\textwidth]{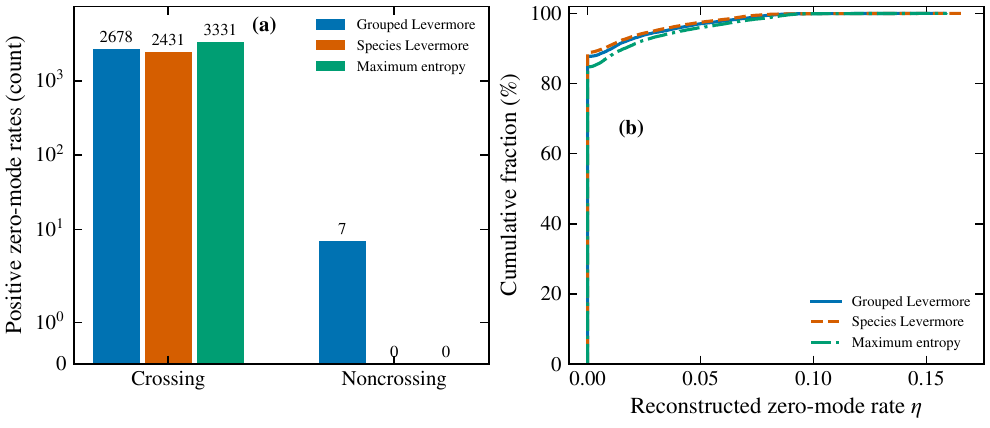}
\caption{Closure comparisons in the retained SpEC slice: (a) positive shifted-zero-mode counts by reconstructed crossing stratum and closure (zero counts are annotated, not positive bars on the logarithmic axis); (b) cumulative distribution of reconstructed rates in crossing-labeled cells, normalized by $\mu\sqrt{N_+N_-}$. The crossing labels refer to species maximum-entropy (ME) reconstructions.}
\label{fig:gridclosure}
\end{figure}

The slice exhibits closure-dependent zero-mode growth (figure~\ref{fig:gridclosure}): species ME reconstruction gives 21,805 crossing labels and 28,847 noncrossing labels. In the latter group the grouped Levermore pressure produces seven positive zero-mode rates, whereas species-wise Levermore and species ME give none in the stored calculation. These seven rates demonstrate the dependence of the zero-mode spectrum on the order of closure and species summation. The pressure map is nonlinear in the flux factor (eq.~\eqref{eq:closure}); applying it after summation generally differs from summing individually closed pressures. The sign-definite reconstructed distribution has a real temporal spectrum \cite{Dasgupta2022}. The grouped pressure preserves the summed first moments but need not admit a completion preserving all individual species moments. Thus its positive rates in this stratum do not contradict the sign-definite ME profiles, nor do they establish a species-compatible growing witness. The reconstructed crossing label does not establish the sign structure of the true transport angular distribution \cite{JohnsNagakura2021,Richers2022,Tsuzurugi2026}.

\begin{figure}[t]
\centering\includegraphics[width=.96\textwidth]{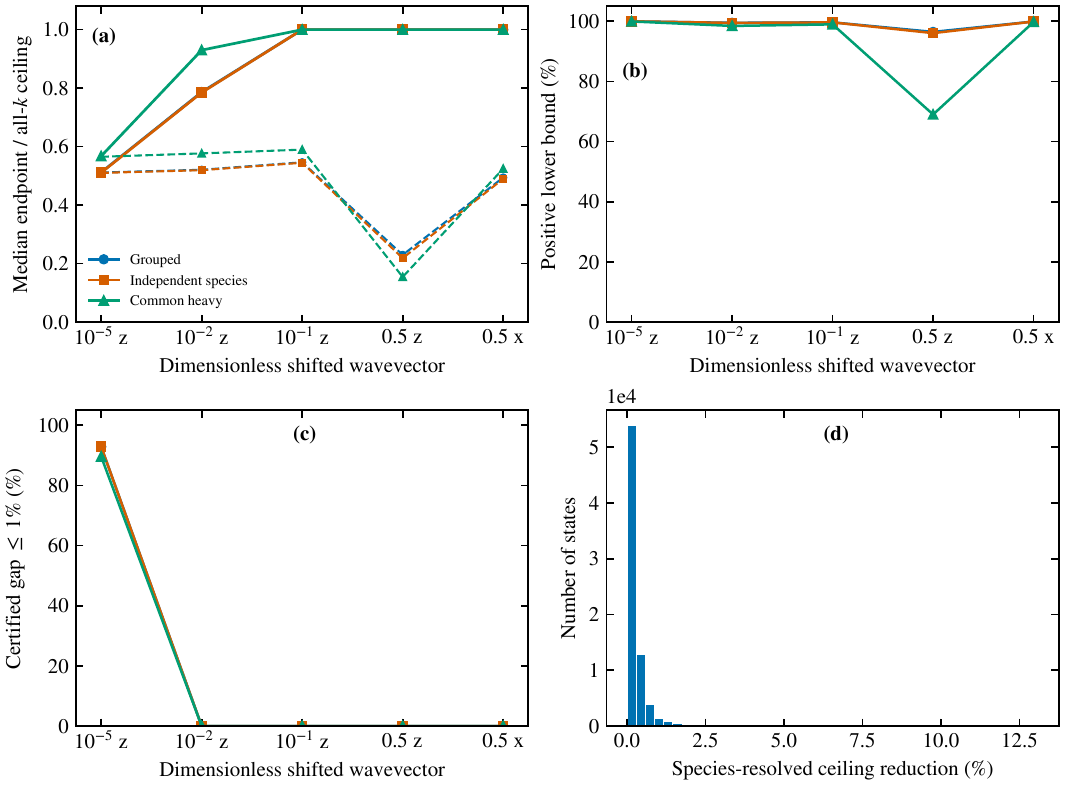}
\caption{Certified growth brackets at prescribed nonzero shifted wavevectors in the three admissible domains. (a) Median normalized endpoints relative to the corresponding all-wavevector ceiling (solid: upper; dashed: lower); (b) positive lower endpoints; (c) fraction with relative gap at most 1\%; (d) reduction of the species-resolved all-wavevector upper estimate relative to the grouped ceiling. The gap is relative to the upper endpoint. The horizontal positions in (a)--(c) are five discrete wavevector choices, not a continuous scan.}
\label{fig:directional-data}
\end{figure}
For each of the three domains (grouped, IS and CH) we evaluate five normalized shifted wavevectors: magnitudes $10^{-5}$, $0.01$, $0.1$ and $0.5$ along the coordinate $z$ axis, and $0.5$ along the $x$ axis. These directions are prescribed in the simulation coordinates and need not align with the local flux. Of 1,129,185 state--domain--wavevector combinations, 1,096,642 have certified positive lower endpoints and 207,310 have relative gaps at most 1\%. Directional upper estimates improve the corresponding all-wavevector ceiling by a relative amount greater than $10^{-8}$ in 430,326 combinations, with a maximum reduction of 99.34\% (figure~\ref{fig:directional-data}). The streaming diagonal changes with direction and magnitude, shifting the frequencies at which different angular components can couple; the directional residual in eq.~\eqref{eq:directional-residual} accounts for this constraint whereas the all-wavevector supremum optimizes over it. Large ceiling reductions are therefore possible at prescribed wavevectors without contradicting the exact grouped all-wavevector result. The positive lower endpoints cover 97.12\% of the sampled combinations, while the directional upper improvements cover 38.11\%; these are distinct measures of constructive growth compatibility and rate-exclusion capability.

In the archived survey all 207,310 brackets with relative gaps at most 1\% occur at the smallest tested normalized wavevector; no such tight bracket is recorded at the other four wavevectors. These counts quantify the precision of the enclosures at the sampled wavevectors: the smallest wavevector probes the near-zero-mode regime, while the other four test streaming at larger normalized magnitudes. The concentration of narrow enclosures does not establish monotonicity of the exact maximum with wavevector magnitude. The archived restricted-domain all-wavevector reference values are upper enclosures; for the CH domain, the underlying supremum is given analytically by eq.~\eqref{eq:ch-exact}. Table~\ref{tab:optimization} summarizes the prescribed-wavevector enclosures and their constructive compatibility certificates.

\begin{table}[t]
\centering\small
\caption{Optimization enclosures in the species-compatible zero-mode domains and in the prescribed-wavevector survey. The last row includes all three domains and five wavevectors; entries are combinations, not additional transport states. A positive lower endpoint certifies an admissible growing witness.}
\label{tab:optimization}
\begin{tabular}{lrrr}\toprule
Problem & Entries & Exact saturation & Gap $\leq1\%$\\\midrule
Zero mode, independent & 75,279 & 13,897 & 75,189\\
Zero mode, common heavy & 75,279 & 12,001 & 74,336\\
Nonzero wavevectors & 1,129,185 & -- & 207,310\\\bottomrule
\end{tabular}
\end{table}
\paragraph{Common-heavy domain restriction and reconstructed kinetic ambiguity.} Recomputation of the CH spectral bound for all 75,279 states reproduces the archived interval upper endpoints. The nominal exact CH supremum divided by the archived grouped upper enclosure has dataset-wise medians of 74.43, 87.86, 79.26 and 72.08\% for the four datasets; the smallest ratio is 24.10\% in SpEC. This compares distinct admissible domains, not the two grouped ceilings of corollary~\ref{cor:reduction}. It does not measure a reduction of realized growth.

For the 200 selected states, a nested search retains the previous best witnesses and tests 16 new profiles per model on the same 54 shifted wavevectors. For these equal-heavy-moment inputs, every CH witness is also admissible in the IS domain. The IS estimate is the maximum over the union of the two sampled profile sets, so the 67 reversed orderings in the original separate searches disappear by construction. This restores the required domain ordering but does not certify either sampled maximum as optimal. Table~\ref{tab:nested-kinetic} distinguishes the original independent search from the nested estimates. Relative to the initial nested maxima, the extended search improves the IS estimates in 64 states and the CH estimates in 71 states. The common-heavy fractions relative to their own exact supremum are higher than those relative to the grouped ceiling, illustrating the distinction between domain restriction and search coverage. The original independent-species ME pressure surrogates yield median grouped fractions of 26.37, 25.94, 19.29 and 8.04\%; at shifted zero they give positive normalized growth above $10^{-8}$ in 77 of 200 states, versus 200 of 200 for the original independent witnesses. The nested independent maxima exceed archived rates in all 150 selected Emu states. These are sampled linear-mode rates for admissible reconstructed backgrounds, not estimates of the actual archived evolution rate. The comparison quantifies sampled moment-compatible growth; it neither validates matched transport rates nor provides a population-weighted estimate. A 55-digit reevaluation of 106 selected best-performing witnesses from stored rounded inputs checks numerical consistency but is not an interval certificate.
\begin{table}[t]
\centering
\caption{Median state-wise sampled growth fractions (percent). All columns use the archived grouped ceiling except the last, which uses the nominal exact CH supremum. Each dataset contributes 50 selected states. IS: independent species; CH: common heavy.}
\label{tab:nested-kinetic}
\begin{tabular}{lrrrrr}\toprule
Dataset & Initial IS & Initial nested & Refined IS & Refined CH & CH/exact\\\midrule
Emu 3 ms &65.91&66.16&67.39&61.53&86.00\\
Emu 5 ms &73.53&76.75&77.32&76.02&86.89\\
Emu 7 ms &66.69&67.63&69.12&65.05&84.65\\
SpEC 7 ms &57.51&59.14&60.27&58.14&80.08\\\bottomrule
\end{tabular}
\end{table}

\paragraph{Targeted bracket refinement.}\label{sec:merger-pilot} In a targeted study of 500 cases with relative gaps above 1\% (125 per selected nonzero shifted mode), 259,000 eigenvalue evaluations and isolated-root certificates improve 467 lower endpoints by more than $10^{-12}$ in normalized units. Median relative width decreases from 53.17 to 44.10\%, and the 90th percentile from 92.46 to 72.25\%. The refined brackets remain wider than 1\% in the selected cases, leaving the original population count of 207,310 tight brackets among 1,129,185 combinations (18.36\%) unchanged. With the upper endpoints fixed, this refinement study isolates improvements from the feasible-witness search; the residual gap can reflect both upper relaxation and witness selection.

A separate upper-bound investigation uses spectral coupling and singular-value Schur tests (supplement). Neither the 500 difficult cases nor a broader sample of 12,000 brackets on 800 states yields a smaller certified upper endpoint; the two samples share 12 state--domain--wavevector combinations (12,488 distinct combinations in 12,500 comparisons). The broader sample retains 2,019 tight brackets, all at the smallest tested nonzero shifted mode. The original certified brackets remain valid and unchanged. Their widths reflect both the relaxation used for the upper bound and the quality of the feasible witnesses, rather than wavevector dependence alone.

\paragraph{Extended modal screening.} Extending the illustrative horizons to eleven values from 0.001 to 100 ns and targets to 1, 5, 10 and 20 e-folds gives 3,312,276 exact rational state--criterion comparisons using inherited endpoint enclosures and nominal constants. For 20 e-folds in 1 ns the combined and exact ceilings exclude 47,493 and 52,115 states respectively. In SpEC, for 20 e-folds in 10 ns, the counts are 2,546 and 6,860. The paired median archived-to-minimum timescale ratios for Emu are 6.573, 14.505 and 13.982. These are conditional frozen-background exclusions, not residence-time estimates or nonlinear conversion predictions.

\subsection{Axial and oblique mode growth}
We next hold the reconstructed angular profiles fixed and compare axial and 3D searches, a distinct problem from optimization over angular completions. 3D perturbations need not respect the symmetry of the axial scan, and their streaming term depends on the full dot product $\boldsymbol k\cdot\boldsymbol v$ \cite{Izaguirre2017,Capozzi2019,Grohs2023,Froustey2024}. The survey comprises 250 reconstructed crossing profiles per sample and 50 SpEC sign-definite controls. Analytic azimuthal integration about the trial wavevector reduces the species response to polar integration. A uniform search is followed by targeted expanded and crossing-normal searches for weak roots. Across 536,753 grid evaluations and additional phase-velocity trials, growing roots are detected in 986 of the 1,000 crossing profiles. The remaining 14 profiles are weak SpEC crossings for which the searches did not resolve a growing root; their sign-resolved mass ceilings range from $7.86\times10^{-8}$ to $1.22\times10^{-4}$ in normalized units. Small opposite-sign masses restrict the coupling norm and hence the growth-rate ceiling; the corresponding small imaginary frequencies are difficult to resolve numerically. The detection fraction is 98.6\%; the sign-resolved ceilings constrain growth in the 14 unresolved profiles.

\begin{figure}[t]
\centering\includegraphics[width=.96\textwidth]{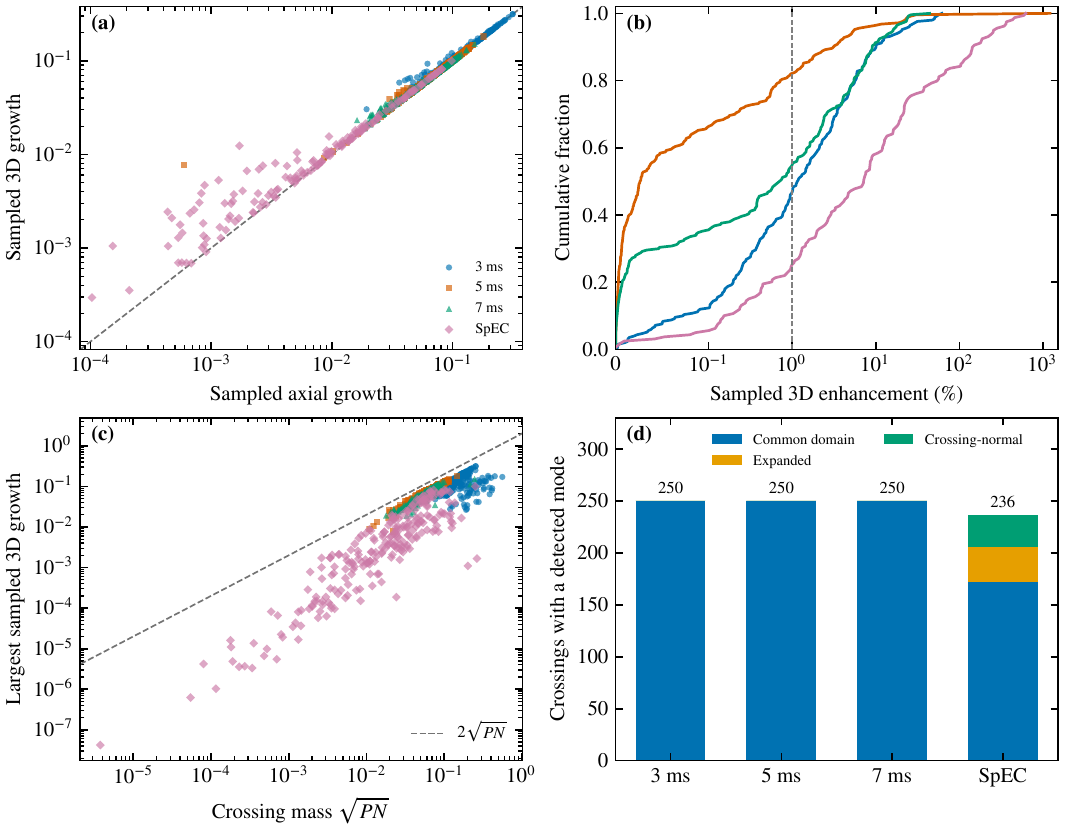}
\caption{(a) Matched uniform-search axial and 3D rates; (b) relative enhancement distributions for matched searches; (c) final detected rates versus $\sqrt{PN}$, where $P$ and $N$ are the positive and negative Jordan masses divided by $\sqrt{N_+N_-}$; the dashed line is the normalized mass ceiling $2\sqrt{PN}$; (d) cumulative detection counts by search stage. The largest detected rates in the indicated searches are normalized by $\mu\sqrt{N_+N_-}$.}
\label{fig:oblique-rates}
\end{figure}
Among the 909 matched uniform-search profiles, 410 have a sampled 3D enhancement above 1\% and 124 above 10\%; the median relative enhancement is 0.713\%. A small sampled axial growth rate can increase the relative enhancement; we therefore also report the absolute growth-rate increment (median $3.82\times10^{-4}$ in normalized units). The pooled rank correlation of relative enhancement with crossing fraction is $-0.733$, indicating an association between larger ratios and weaker crossings, without establishing causality. Figure~\ref{fig:oblique-rates} separates uniform and targeted results.

Independent spectral verification comprises 1,919 tensor-response entries and 500 direct angular-space entries. For the direct angular-space comparisons, the maximum accepted complex-frequency difference is $7.01\times10^{-13}$. The agreement supports the identification of the computed dispersion branches. An enhancement relative to the sampled axial rate may reflect both the additional directions available to the mode and incomplete maximization in the axial search. For the separate 45-profile certified search, the median relative global enclosure width, normalized by the upper endpoint, is 18.24\% and the maximum is 33.17\%. These enclosures quantify fixed-profile optimization uncertainty separately from the grouped optimum. Together, the matched searches and certified intervals distinguish observed directional enhancements from the uncertainty in maximizing over the continuous wavevector domain. Independent reconstruction-error assessment requires matched angle-resolved transport data, of the type studied in refs.~\cite{Richers2022,Urquilla2026}; the present comparison uses archived rates and reconstructed profiles rather than matched raw angular data.

\paragraph{Conditional physical wavelengths.} For the 400 best witnesses from the original reconstructed kinetic benchmark (before the nested refinement), let $r=|\widehat{\boldsymbol k}+\boldsymbol G_1/\sqrt{N_+N_-}|$ and assume $|\boldsymbol\Lambda/S|\leq B$. The triangle inequality gives
\begin{equation}
 \frac{2\pi c}{S(r+B)}\leq\lambda\leq\frac{2\pi c}{S\max(r-B,0)},
\end{equation}
where $S$ is expressed in inverse seconds, and zero denominator denotes an unbounded endpoint (the zero physical wavevector has infinite wavelength). At zero matter current, median wavelengths for independent-species witnesses in the four samples are 1.88134, 0.04603, 0.13666 and 2.12467 cm. For assumed $B=1$ and 10, the upper endpoints are unbounded in 13 and 140 of the 400 cases, respectively. The wavelength intervals are evaluated in floating-point arithmetic, not as outward-rounded certificates. The matter-current bounds are illustrative, not measured; actual wavelength accessibility requires local matter current, background gradients, resolution and residence time.

\FloatBarrier
\section{Summary and Conclusions}
\label{sec:summary-conclusions}

We have established closure-free bounds on temporal fast neutrino flavor growth from neutrino number densities and vector fluxes. For the grouped moment-compatible domain, the exact supremum over angular measures and all real 3D wavevectors is given by eq.~\eqref{eq:exact-supremum}, which requires only the largest singular value of a real $4\times4$ matrix. This result imposes no axial symmetry or finite wavevector range; its relation to the axial compatibility and shifted-zero-mode results reported in ref.~\cite{Tsuzurugi2026} is discussed in the Introduction. The reduction follows from the bilinear angular coupling and the fixed mean and total variance on the unit sphere. Constructive sharpness follows from two-chord completions and the freedom to align their streaming frequencies. For coincident interior means, the uniform resolvent estimate establishes spectral persistence in the compensating-atom limit even when the real wavevector diverges. Thus the ceiling is pointwise optimal throughout the grouped moment domain, not merely at pure-beam boundaries. High-precision witness calculations corroborate the limiting construction. The sharp maximum fractional reduction relative to the elementary combined ceiling is $1-1/\sqrt{2}$. Finite-cap searches reach 99\% of the unrestricted supremum in all 120 original synthetic cases and 110 of 120 boundary stress cases, including all 40 selected merger-moment reconstructions. These finite-cap results quantify proximity to the unrestricted ceiling for the tested configurations.

We have also extended the moment-based zero-mode formulation \cite{Dasgupta2018,Johns2020} to an exact species-compatible signed pressure domain and constructed upper and feasible lower growth bounds at shifted zero and prescribed nonzero wavevectors. Identical heavy-flavor angular measures cancel exactly, yielding the electron-sector unrestricted supremum; equality of heavy moments alone does not imply this cancellation. Resolving individual species removes between-species variance from the freely assignable pressure residual, explaining why stronger moment constraints can reduce the admissible maximum. For nonsaturated zero-mode inputs, the rank-one reduction makes the pressure optimization a four-angular-coordinate problem. Saturation instead requires a separate feasibility condition: the spherical shell of rank-one residual actions can exclude targets contained in the full realizable ball. At finite wavevectors, directional streaming imposes additional restrictions that cannot be captured by the pressure alone. A representation with at most ten atoms per nonzero species preserves a specified growing root and the input moments, and suffices for a positive fixed-wavevector optimum. For independent species, the block-norm construction supplies an unrestricted upper bound; exact sharpness is established for the grouped and CH domains. These results complement closure-based stability calculations \cite{Froustey2024,Kneller2025,Froustey2026}: upper endpoints exclude rates uniformly over the specified domain, whereas lower endpoints certify growth in explicit compatible completions.

Across 75,279 merger transport states, the exact grouped ceiling improves the elementary combined geometric--Schur ceiling in every retained state, by up to $29.29\%$, and lies above all 24,627 archived Emu rates \cite{Richers2024,RichersData2024}. Analytical saturation of the zero-mode flux ceiling certifies the independent-species maximum in 13,897 states, and the certified relative gap is at most $1\%$ in 75,189 states. At prescribed nonzero wavevectors, directional estimates improve the corresponding all-wavevector upper estimates in 430,326 of 1,129,185 state--domain--wavevector combinations. Relative enclosure widths are at most $1\%$ in 207,310 combinations (18.36\%). Targeted lower-endpoint refinement improves 467 of 500 difficult cases; the original upper endpoints remain the certified reference after the additional tests described in section~\ref{sec:merger-pilot}. Nested kinetic searches on 200 selected states respect the common-heavy and IS domain inclusion by construction; they quantify the range of sampled growth associated with compatible angular completions. In the matched uniform-search sample, 410 of 909 profiles exhibit a sampled 3D growth enhancement above $1\%$ relative to the axial search. Changing the propagation direction changes the streaming frequencies of the coupled angular components, consistent with 3D flavor studies \cite{Grohs2023,Froustey2024}; the enhancements refer to the matched sampled searches. The separate 45-profile certified search gives median and maximum relative global enclosure widths of $18.24\%$ and $33.17\%$, quantifying the remaining fixed-profile optimization uncertainty.

The timescale analysis translates the exact growth ceiling into a moment-only screening criterion: $U_{\rm opt}T<m$ excludes $m$ or more modal e-folds in an assumed interval $T$ for the frozen collisionless linear background. Across 1,580,859 state--criterion comparisons, the refined ceiling yields additional exclusions relative to the elementary combined bound. The largest gain among the original 21 tested SpEC criteria is 7,346 additional exclusions for five e-folds in $1\,\mathrm{ns}$, representing $14.50\%$ of the retained slice. The logarithmic variance decomposition in the retained SpEC slice indicates dominant density-scale variation, without removing the angular information required by the exact ceiling. The ceiling excludes rates without angular reconstruction; rates not excluded require further analysis to establish realizability.

The exact grouped ceiling supplies a uniform rate-exclusion criterion and, in the specified Jordan-sector weighted norm, an exponential envelope for linear evolution. Species-compatible and prescribed-wavevector brackets quantify the consequences of additional angular and streaming constraints. The framework provides a quantitative basis for prioritizing angular reconstruction and kinetic calculations. Extensions to evolving backgrounds require physical wavelength accessibility and residence-time information, while matched angle-resolved data and tighter prescribed-wavevector enclosures would further constrain the local growth problem. The present results concern local linear dynamics; nonlinear flavor evolution lies outside this scope.

\paragraph{Acknowledgments.}
Support is gratefully acknowledged from the Institute of Research and Training at Hajee Mohammad Danesh Science and Technology University, Bangladesh.

\paragraph{Conflict of interest.}
The authors declare no competing interests.

\paragraph{Data Availability Statement.}
The public merger-transport inputs are available on Zenodo \cite{RichersData2024}. The reproducibility material is available at \url{https://doi.org/10.5281/zenodo.25146511}. It records their provenance and contains the compact extracts and derived per-state tables. The reproducibility material also includes the numerical benchmarks and verification tests.

\paragraph{Code Availability Statement.}
The same Zenodo record (\url{https://doi.org/10.5281/zenodo.25146511}) contains the computational routines for the moment bounds, spectral calculations, certificates and rate-screening comparisons. The numerical calculations use NumPy and SciPy \cite{Harris2020,Virtanen2020}.

\paragraph{Declaration of generative artificial intelligence (AI) use.}
ChatGPT (OpenAI) was used only for language polishing.

\appendix
\section{Mathematical proofs and moment realizability}
\label{app:proofs}
\paragraph{Real-wavevector bound.}
On the two Jordan sectors the diagonal blocks are self-adjoint and the off-diagonal blocks are $\mu C,-\mu C^\dagger$. For a growing eigenvector the projected imaginary parts give $\gamma\|s_+\|^2=\gamma\|s_-\|^2=\mu\operatorname{Im}\langle s_+,Cs_-\rangle$. For $\gamma>0$ both sector norms are nonzero and equal; dividing the Cauchy--Schwarz inequality by their product gives $\gamma\leq\mu\|C\|$. The squared kernel integral, the covariance trace bound and the Schur row--column test give eqs.~\eqref{eq:hs-coupling}--\eqref{eq:schur}; expanded calculations are provided in the Supplemental Material, section S1.

\paragraph{Exact pressure domain.}
Integration of the rank-one outer product of \((1,\boldsymbol v)^{\mathsf T}\) gives
\begin{equation}
 M=\begin{pmatrix}N&\boldsymbol F^{\mathsf T}\\\boldsymbol F&P\end{pmatrix}
 \succeq0,\qquad \operatorname{tr}P=N .
 \label{eq:block}
\end{equation}
For \(N>0\) these conditions are equivalent to eq.~\eqref{eq:cone} by the Schur complement. For sufficiency, factor \(M=YY^{\mathsf T}\) using \(\operatorname{rank}M\) columns and set \(J_{\mathrm s}=\operatorname{diag}(-1,1,1,1)\). The trace of \(Y^{\mathsf T}J_{\mathrm s}Y\) vanishes. An orthogonal rotation makes every diagonal entry zero: a traceless real symmetric matrix has a zero Rayleigh-quotient direction (or is zero), and its compression to the orthogonal complement remains traceless. Induction gives the required orthonormal basis. Each nonzero rotated column \((a_j,\boldsymbol x_j)^{\mathsf T}\) thus satisfies \(|\boldsymbol x_j|=|a_j|\) and gives a physical atom of weight \(a_j^2\) in direction \(\boldsymbol x_j/a_j\). There are at most four atoms. At \(N=0\), positivity and the trace condition force \(P=0\) and \(\boldsymbol F=0\), giving the zero measure. The construction is a sphere-specific quadratic-preserving decomposition \cite{SturmZhang2003}; related finite cubature existence results are discussed in ref.~\cite{BayerTeichmann2006}.

\paragraph{Aligned witness.}
For a unit vector $\boldsymbol u$ and $X\succeq0$ with trace $r$, write $X\boldsymbol u=t\boldsymbol u+\boldsymbol b$ with $\boldsymbol b\perp\boldsymbol u$. Positivity gives $0\le t\le r$ and $|\boldsymbol b|^2\le t(r-t)$. Conversely, for $t>0$ the tensor
\begin{equation}
 X=\frac{(t\boldsymbol u+\boldsymbol b)(t\boldsymbol u+\boldsymbol b)^{\mathsf T}}{t}
 +\frac{r-t-|\boldsymbol b|^2/t}{2}(I_3-\boldsymbol u\boldsymbol u^{\mathsf T})
\end{equation}
is PSD with trace $r$ and the required action. For $t=0$, take $X=r(I_3-\boldsymbol u\boldsymbol u^{\mathsf T})/2$. Subtracting the two residual balls gives eq.~\eqref{eq:ball}; choosing the allowed $d$ nearest $a$ maximizes the longitudinal two-dimensional growth. The explicit signed construction is in Supplemental Material, section S1.

\paragraph{Constructive sharpness of the spectral-norm bound.}
The chord endpoints through an interior mean $\boldsymbol a$ are $\boldsymbol v_\pm=\boldsymbol a+\tau_\pm\boldsymbol x$, where $\tau_\pm=-\boldsymbol a\cdot\boldsymbol x\pm\sqrt{(\boldsymbol a\cdot\boldsymbol x)^2+s}$. Weights $w_+=-\tau_-/(\tau_+-\tau_-)$ and $w_-=1-w_+$ give zero mean displacement and variance $s$. The vectors with components $\sqrt{w_i}$ and $\sqrt{w_i}\tau_i/\sqrt{s}$ are orthonormal, yielding eq.~\eqref{eq:chord-compression}. The spatial parts of real leading singular vectors of $H$ select the optimizing chord directions; a vanishing spatial part allows any unit direction.

For distinct interior means, the endpoints are affinely independent when $(\boldsymbol b-\boldsymbol a)\cdot(\boldsymbol x\times\boldsymbol y)\ne0$, a dense set of pairs. The weighted kinetic matrix has diagonal blocks $\operatorname{diag}(\boldsymbol k\cdot\boldsymbol v_i)+A$ and $\operatorname{diag}(\boldsymbol k\cdot\boldsymbol w_j)+D$, and cross blocks $C,-C^{\mathsf T}$ including the interaction scale. The positive kernel admits strictly positive leading singular vectors $l,r$ \cite{HornJohnson2012}. Set $d_i=-(Al)_i/l_i$ or $-(Dr)_i/r_i$ on each support and solve $\boldsymbol k\cdot(\boldsymbol n_i-\boldsymbol n_0)=d_i-d_0$ for the common endpoint list $\boldsymbol n_i$. Both diagonal blocks act with eigenvalue $h=\boldsymbol k\cdot\boldsymbol n_0-d_0$; $(l,ir)^{\mathsf T}$ has eigenvalue $h+i\|C\|_2$. Generic approximations prove the supremum for degenerate chords. With one pure mean, choose the interior chord to avoid the pure endpoint (a dense set of directions); at most three distinct sphere points suffice, and the maximizing chord is recovered by continuity; with two pure means use eq.~\eqref{eq:saturation}.

For equal interior means, choose nonparallel chord directions and a unit vector $\boldsymbol z$ outside their affine plane. Replace the plus core mean by $(\boldsymbol a-\epsilon\boldsymbol z)/(1-\epsilon)$ and its mass by $(1-\epsilon)N_+$, and add the compensating atom $\epsilon N_+$ at $\boldsymbol z$. For sufficiently small positive $\epsilon$ the core mean remains interior and its displacement from $\boldsymbol a$ has a nonzero component normal to the chord plane. The total mass and first moment are unchanged. The normalized growing core eigenvector, extended by zero on the extra atom, has residual at most $2\mu\sqrt{\epsilon N_+[(1-\epsilon)N_++N_-]}$. Only the added row contributes to the residual, because the added component of the vector is zero; the kernel is bounded by two. This bound is independent of streaming. For an $n\times n$ matrix $M$, set $K=\|(M-M^\dagger)/(2i)\|_2$ and $d=\operatorname{dist}(\lambda,\operatorname{spec}M)>0$. To see the estimate, write a unitary Schur form as $D+U$, with $D$ diagonal and $U$ strictly upper triangular. The off-diagonal entries of its anti-Hermitian part give $\|U\|_{\rm F}\leq 2\sqrt n K$, and $\|(D-\lambda I)^{-1}\|_2\leq d^{-1}$. The product $(D-\lambda I)^{-1}U$ is strictly upper triangular and its $n$th power vanishes. Expanding the inverse as a finite geometric series gives
\begin{equation}
 \|(M-\lambda I)^{-1}\|_2
 \leq \sum_{j=0}^{n-1}\frac{(2\sqrt n K)^j}{d^{j+1}} .
\end{equation}
For the five-atom construction $K$ is uniformly bounded by the interaction norm, even as the real wavevector diverges. If the spectral distance were bounded away from zero along a subsequence, the product of this resolvent bound and the vanishing residual would contradict unit normalization. Hence a growing eigenvalue of the full matrix approaches the core eigenvalue. Taking successively accurate chord directions establishes sharpness. For interior means, moment-corrected smoothing at each fixed finite witness wavevector and Rouch\'e's theorem extend the supremum to smooth interior densities; no uniform density cap or finite-wavevector attainment is implied. Supplemental Material, section S1 supplies the full limiting proofs.

\subsection{Species-compatible extrema and prescribed-wavevector compactness}
\label{app:physical}
The indefinite metric $J_0=\operatorname{diag}(-1,1,1,1)$ gives $L_0^{\mathsf T}J_0=J_0L_0$. If $V$ spans the generalized eigenspaces in the upper half-plane and $L_0V=VA$, then $A^\dagger(V^\dagger J_0V)=(V^\dagger J_0V)A$. The spectra of $A^\dagger$ and $A$ are disjoint, so $V^\dagger J_0V=0$. Projection onto the single negative coordinate is injective on this neutral subspace; hence its dimension is at most one and a growing eigenvalue is algebraically simple. With eigenvector $(1,\boldsymbol w^{\mathsf T})^{\mathsf T}$ normalized in its first coordinate, the growth derivative on symmetric pressure perturbations is $\mu\operatorname{tr}(GY)$ with $G=\operatorname{Im}[\boldsymbol w\boldsymbol w^{\mathsf T}/(\boldsymbol w^{\mathsf T}\boldsymbol w-1)]$. At a positive maximum, trace-constrained residuals maximize and minimize this linear functional. Simple extreme eigenvalues, or a rank-one replacement preserving the eigenpair in the degenerate case, give eq.~\eqref{eq:rank-one-optimum} away from flux saturation. At saturation the rank-one actions fill a shell, whereas the full PSD actions fill a ball; the inner-radius obstruction is derived in Supplemental Material, section S1. Weak compactness and the bound $|\omega|\le |\boldsymbol k|+2\mu M$, with $M=\sum_i N_i$ the total mass, give attainment of a positive fixed-wavevector supremum and upper semicontinuity as the wavevector varies. Persistence of isolated growing roots gives lower semicontinuity at positive growth, while nonnegativity gives it at zero growth. Thus the optimized growth is continuous in the real wavevector. The full proofs, including the explicit pressure gradient, ten-atom representation, directional enclosures and boundary cases, are in Supplemental Material, section S1.

\section{Computational methods and numerical verification}
\label{app:numerics}
\paragraph{Input and normalization.}
Input selection and the archived fields are described in section~\ref{sec:mergers} and Supplemental Material, section S2 \cite{RichersData2024}. For densities expressed in \(\mathrm{cm}^{-3}\), the scale \(\mu\sqrt{N_+N_-}\) is converted to \(\mathrm{s}^{-1}\) by multiplying \(\sqrt{N_+N_-}\) by \(\sqrt{2}G_{\mathrm F}(\hbar c)^3/\hbar\), with $G_{\mathrm F}$ in inverse-energy-squared units and consistent energy units for $\hbar c$ and $\hbar$. For the dimensionless merger comparisons, both the frequency and shifted wavevector in natural units are divided by the same grouped scale $\mu\sqrt{N_+N_-}$, including in the restricted species domains. The conversion uses nominal constants and does not propagate transport uncertainties.

\paragraph{Pressure completions and thresholds.}
The Levermore pressure at flux factor \(f=|\boldsymbol F|/N\) is \cite{Levermore1984}
\begin{equation}
 \chi=\frac{3+4f^2}{5+2\sqrt{4-3f^2}},\qquad
 P=N\left[\frac{1-\chi}{2}I_3+
 \frac{3\chi-1}{2}\widehat{\boldsymbol F}\widehat{\boldsymbol F}^{\mathsf T}\right].
 \label{eq:closure}
\end{equation}
For $N>0$, realizability requires $0\le f\le1$. At zero flux $P=NI_3/3$; at unit flux $P=N\widehat{\boldsymbol F}\widehat{\boldsymbol F}^{\mathsf T}$. A zero-mass measure contributes zero pressure. Grouped Levermore closure applies this formula separately to the summed moments of each sign sector; species-wise Levermore closure applies it to each species before signed summation. Both spectra follow from eq.~\eqref{eq:zero-mode}; neither closure supplies an upper bound on the unknown growth rate by itself.

\paragraph{ME profiles and angular roots.}
For species \(b\) we use \cite{Minerbo1978,Richers2024}
\begin{equation}
 \frac{dF_b}{d\Omega}
 =\frac{N_b Z_b}{4\pi\sinh Z_b}\exp(Z_b\widehat{\boldsymbol F}_b\cdot\boldsymbol v),
 \qquad \coth Z_b-\frac1{Z_b}=\frac{|\boldsymbol F_b|}{N_b},
 \label{eq:me}
\end{equation}
with its isotropic limit at \(Z_b=0\). This density formula applies for $N_b>0$ and a flux factor below unity; a unit flux factor is the weak single-beam limit, and a zero-mass species is omitted. Following the ME crossing approach of ref.~\cite{Richers2022}, take the logarithm of the ratio of two positive profiles. It is \(c+\boldsymbol b\cdot\boldsymbol v\), where \(c\) is the logarithm of the prefactor ratio and \(\boldsymbol b\) is the difference of their directional exponent vectors. Its extrema on the sphere are \(c\pm|\boldsymbol b|\); hence a strict sign change occurs if and only if \(|c|<|\boldsymbol b|\). Equality gives a zero without a sign change when the exponent difference is nonzero; if both $c$ and $|\boldsymbol b|$ vanish, the profiles coincide. This two-profile test classifies the SpEC slice using reconstructed electron-species distributions, with the equal reconstructed heavy-flavor profiles canceling. It is not a general crossing test for four independent angular distributions.

For growing modes, the angular dispersion integral has no real-velocity pole because $\operatorname{Im}\omega>0$. Angular roots follow from eq.~\eqref{eq:dispersion-general}. Supplemental Material, section S2, specifies the 83 pressure completions, the 45-profile benchmark, the wavevector grids, the quadrature settings, the spectral and bracket verification, and the conditional timescale comparisons.

The additional finite-cap, reconstructed kinetic, prescribed-wavevector refinement and physical screening benchmarks are documented in the reproducibility material and Supplemental Material, section S2. A sampled maximum is not a certified optimum, and failure to resolve a growing root is not a stability certificate. High-precision reevaluation of stored floating-point inputs checks numerical consistency; it does not certify exact moment feasibility or a root enclosure. The outward-rounded isolated-root certificates used for the prescribed-wavevector refinement study instead bound the imaginary part of a root of the enclosed witness matrix. The relative bracket width is $(U-L)/U$ for $U>0$, with $L$ and $U$ the lower and upper endpoints; it measures enclosure precision rather than a physical growth uncertainty. The archived population checks assess consistency of the stored certificates; the scope of the numerical replay is specified in Supplemental Material, section S2.

\bibliographystyle{jsty3-author}
\bibliography{references}
\clearpage
\section*{Supplemental Material}
\setcounter{section}{0}
\setcounter{subsection}{0}
\counterwithout{equation}{section}
\setcounter{equation}{0}
\setcounter{figure}{0}
\renewcommand{\thesection}{S\arabic{section}}
\renewcommand{\theequation}{S\arabic{equation}}
\renewcommand{\thefigure}{S\arabic{figure}}
\renewcommand{\theHsection}{supp.\arabic{section}}
\renewcommand{\theHequation}{supp.\arabic{equation}}
\renewcommand{\theHfigure}{supp.\arabic{figure}}
Bibliographic references in this supplement use the numbering of the main article.
\section{Mathematical proofs and moment realizability}
\label{supp-app:proofs}
\paragraph{Real-wavevector bound.}
Write \(dG=dG_+-dG_-\) in Jordan form, with \(dG_\pm\le dF_\pm\). On \(L^2(dG_+)\oplus L^2(dG_-)\) the off-diagonal blocks are \(\mu C\) and \(-\mu C^\dagger\); \(C\) has kernel \(1-\boldsymbol v\cdot\boldsymbol w\) and the diagonal blocks are self-adjoint. The imaginary parts of the projected equations imply
\begin{equation}
 \gamma\|s_+\|^2=\mu\operatorname{Im}\langle s_+,Cs_-\rangle
 =\gamma\|s_-\|^2.
 \label{supp-eq:equal-norm}
\end{equation}
For \(\gamma>0\), neither sector can vanish, and eq.~\eqref{supp-eq:equal-norm} gives equal norms. Dividing the Cauchy--Schwarz bound by their product yields \(\gamma\leq\mu\|C\|\leq\mu\|C\|_{\mathrm{HS}}\). If either grouped mass vanishes, the signed measure has one sign and the operator is self-adjoint on its weighted space. By domination, integrating the squared kernel against \(dF_+dF_-\) bounds the squared Hilbert--Schmidt norm and gives the expression stated in section~\ref{sec:all}. For positive grouped masses, using \(\operatorname{tr}(XY)\leq\lambda_{\max}(X)\operatorname{tr}Y\) for positive semidefinite (PSD) \(X,Y\), and then eq.~\eqref{eq:cone}, gives
\begin{align}
 \operatorname{tr}(P_+P_-)
 &\le \frac{(\boldsymbol F_+\cdot\boldsymbol F_-)^2}{N_+N_-}
 +\frac{|\boldsymbol F_+|^2}{N_+}r_-
 +\frac{|\boldsymbol F_-|^2}{N_-}r_++r_+r_-\\
 &=N_+N_--\frac{|\boldsymbol F_+\times\boldsymbol F_-|^2}{N_+N_-}.
 \label{supp-eq:pressure-proof}
\end{align}
The Schur test applies because the kernel is nonnegative. Its row integral against \(dG_-\) is at most \(N_--\boldsymbol v\cdot\boldsymbol F_-\le N_-+|\boldsymbol F_-|\); the column analogue is \(N_++|\boldsymbol F_+|\). Their product bounds \(\|C\|^2\) and establishes eq.~\eqref{eq:schur}. For two beams the off-diagonal entries of the shifted-zero-mode operator in the two angular directions are \(\mu m(1-\boldsymbol n_+\cdot\boldsymbol n_-)\) and \(-\mu p(1-\boldsymbol n_+\cdot\boldsymbol n_-)\), with zero diagonal, where $p=N_+$ and $m=N_-$. Their product yields eq.~\eqref{eq:saturation}.

\paragraph{Exact pressure domain.}
Integration of the rank-one outer product of \((1,\boldsymbol v)^{\mathsf T}\) gives
\begin{equation}
 M=\begin{pmatrix}N&\boldsymbol F^{\mathsf T}\\\boldsymbol F&P\end{pmatrix}
 \succeq0,\qquad \operatorname{tr}P=N .
 \label{supp-eq:block}
\end{equation}
For \(N>0\) these conditions are equivalent to eq.~\eqref{eq:cone} by the Schur complement. For sufficiency, factor \(M=YY^{\mathsf T}\) using \(\operatorname{rank}M\) columns and set \(J_{\mathrm s}=\operatorname{diag}(-1,1,1,1)\). The trace of \(Y^{\mathsf T}J_{\mathrm s}Y\) vanishes. An orthogonal rotation makes every diagonal entry zero: a traceless real symmetric matrix has a zero Rayleigh-quotient direction, and its compression to the orthogonal complement remains traceless. Iteration completes the construction. Each nonzero rotated column \((a_j,\boldsymbol x_j)^{\mathsf T}\) thus satisfies \(|\boldsymbol x_j|=|a_j|\) and gives a physical atom of weight \(a_j^2\) in direction \(\boldsymbol x_j/a_j\). There are at most four atoms. At \(N=0\), the trace condition and positivity force \(P=0\) and \(\boldsymbol F=0\), so the zero measure is the only realization. The construction is a sphere-specific quadratic-preserving decomposition \cite{SturmZhang2003}; related finite cubature existence results are discussed in ref.~\cite{BayerTeichmann2006}.

\paragraph{Aligned witness.}
For a unit vector \(\boldsymbol u\) and \(X\succeq0\) of trace \(r\), write \(X\boldsymbol u=t\boldsymbol u+\boldsymbol b\), with \(\boldsymbol b\) transverse. Positivity of the block matrix and its fixed trace imply \(0\le t\le r\) and \(|\boldsymbol b|^2\le t(r-t)\). These inequalities characterize the ball of attainable residual actions. For \(t>0\), a tensor giving this action is
\begin{equation}
 X=\frac{(t\boldsymbol u+\boldsymbol b)(t\boldsymbol u+\boldsymbol b)^{\mathsf T}}{t}
   +\frac{r-t-|\boldsymbol b|^2/t}{2}(I_3-\boldsymbol u\boldsymbol u^{\mathsf T}).
 \label{supp-eq:witness}
\end{equation}
At \(t=0\) set \(X=r(I_3-\boldsymbol u\boldsymbol u^{\mathsf T})/2\). For a feasible \(d\), let \(X_\pm\) denote the sums of the residual tensors for each sign and put \(R=(R_++R_-)/2\) and \(\boldsymbol h=d\boldsymbol u-B\boldsymbol u-(R_+-R_-)\boldsymbol u/2\). Feasibility gives \(|\boldsymbol h|\le R\). When \(R>0\), choose \(X_\pm\boldsymbol u=(R_\pm/2)(\boldsymbol u\pm\boldsymbol h/R)\) and apply eq.~\eqref{supp-eq:witness} to both, with its separate zero-action prescription when \(t=0\). For a sign containing several species, distribute its residual tensor in proportion to the individual residual traces when their sum is positive; a zero sum requires all residuals to vanish. When \(R=0\), both residuals vanish. The longitudinal block has diagonal \(a,d\) and off-diagonal \(|\boldsymbol g|,-|\boldsymbol g|\), which gives eq.~\eqref{eq:aligned}.

\paragraph{Constructive sharpness of the spectral-norm bound.}
For an interior mean $\boldsymbol a$ and a unit direction $\boldsymbol x$, the chord intersects the sphere at $\boldsymbol v_{\pm}=\boldsymbol a+\tau_\pm\boldsymbol x$, where $\tau_\pm=-\boldsymbol a\cdot\boldsymbol x\pm\sqrt{(\boldsymbol a\cdot\boldsymbol x)^2+s}$. The probabilities $w_+=-\tau_-/(\tau_+-\tau_-)$ and $w_-=\tau_+/(\tau_+-\tau_-)$ have unit sum, zero mean displacement and displacement variance $s$. The vectors with components $\sqrt{w_i}$ and $\sqrt{w_i}\tau_i/\sqrt{s}$ are orthonormal. Applying the analogous construction to $\boldsymbol b$ yields eq.~\eqref{eq:chord-compression}. Conversely, real leading singular vectors of $H$ select the two spatial chord directions (an arbitrary direction suffices for a vanishing spatial component), so the maximum compressed norm equals $\|H\|_2$.

For distinct interior means, the four chord endpoints are affinely independent whenever $(\boldsymbol b-\boldsymbol a)\cdot(\boldsymbol x\times\boldsymbol y)\ne0$. Such direction pairs are dense. On these disjoint supports, the weighted kinetic matrix has diagonal blocks $\operatorname{diag}(\boldsymbol k\cdot\boldsymbol v_i)+A$ and $\operatorname{diag}(\boldsymbol k\cdot\boldsymbol w_j)+D$, and cross blocks $C,-C^{\mathsf T}$, with all masses and $\mu$ included in the interaction matrices. Because $C$ is entrywise positive, its leading singular vectors $l,r$ can be chosen strictly positive \cite{HornJohnson2012}. Set $d_i=-(Al)_i/l_i$ on the plus support and $d_i=-(Dr)_i/r_i$ on the minus support, using a single endpoint list $\boldsymbol n_i$. Solve $\boldsymbol k\cdot(\boldsymbol n_i-\boldsymbol n_0)=d_i-d_0$. Affine independence guarantees a real solution. Both diagonal blocks then act on their respective singular vectors with the same real eigenvalue $h=\boldsymbol k\cdot\boldsymbol n_0-d_0$. The vector $(l,ir)^{\mathsf T}$ has eigenvalue $h+i\|C\|_2$. Continuity in the chord directions proves the supremum claim even for a degenerate maximizing pair. With one pure mean, choose the interior chord to avoid the pure endpoint. Such directions are dense, and any three distinct points on the sphere are affinely independent, so the same construction applies; a maximizing chord with a coincident endpoint is recovered by continuity. With two pure means eq.~\eqref{eq:saturation} applies.

For equal interior means, choose nonparallel chord directions (dense among all pairs), and a unit vector $\boldsymbol z$ outside their affine plane through $\boldsymbol a$. Replace the plus core mean by $(\boldsymbol a-\epsilon\boldsymbol z)/(1-\epsilon)$ and its mass by $(1-\epsilon)N_+$, adding an atom of mass $\epsilon N_+$ at $\boldsymbol z$. For sufficiently small positive $\epsilon$, the core mean remains interior. The full measure has exactly the original mass and first moment. The displacement of the core mean from $\boldsymbol a$ has a nonzero component normal to the chord plane, ensuring affine independence of the four core endpoints. The growing core eigenvalue approaches the desired coupling rate as $\epsilon\to0$. Extending its normalized eigenvector by a zero component on the extra atom gives a unit vector $\psi_\epsilon$ with residual
\[
 \|(M_\epsilon-\lambda_\epsilon I)\psi_\epsilon\|_2
 \leq 2\mu\sqrt{\epsilon N_+[(1-\epsilon)N_++N_-]} .
\]
Only the extra row contributes: the kernel is bounded by two, and the streaming term multiplies the zero component. To justify spectral persistence despite potentially unbounded wavevectors, take a unitary Schur triangularization of the full matrix, with diagonal eigenvalues and strictly upper triangular part $T$. Its entries satisfy $T_{ij}=2i[U^\dagger A_M U]_{ij}$ for $i<j$, where $U$ is the unitary Schur matrix and $A_M=(M-M^\dagger)/(2i)$. More generally, for an $n\times n$ matrix $M$ with $K=\|(M-M^\dagger)/(2i)\|_2$, one has $\|T\|_2\leq\|T\|_{\rm F}\leq2\sqrt n K$. Factoring the diagonal resolvent and expanding the strictly upper triangular factor (nilpotent of order at most $n$) gives
\[
 \|(M-\lambda I)^{-1}\|_2
 \leq\sum_{j=0}^{n-1}\frac{(2\sqrt n K)^j}{d_*^{j+1}},
 \qquad d_*=\operatorname{dist}(\lambda,\operatorname{spec}M)>0 .
\]
For $M_\epsilon$, $n=5$ and $K\leq2\mu(N_++N_-)$ independently of the streaming diagonal. If $d_*$ were bounded away from zero along a sequence with $\epsilon\to0$, the product of this resolvent bound and the residual would tend to zero, contradicting $\|\psi_\epsilon\|_2=1$. Thus $d_*\to0$; if a core eigenvalue already belongs to the full spectrum the spectral distance is zero. More quantitatively, for any fixed reference frequency $L>0$, once $0<d_*\leq L$, the same inequality implies $d_*^5\leq \|(M_\epsilon-\lambda_\epsilon I)\psi_\epsilon\|_2\sum_{j=0}^4(2\sqrt5 K)^j L^{4-j}$. This conservative estimate is sufficient for convergence and is not an asserted sharp asymptotic rate. Hence actual growing eigenvalues approach the target without a finite-wavevector attainment claim.

For smooth interior completions, convolve an atomic witness at a fixed finite real wavevector with a rotationally symmetric smooth approximate identity, whose first-moment multiplier $c_\epsilon<1$ tends to unity. Mix the smoothed probability measure with fraction $e=\sqrt{1-c_\epsilon}$ of a smooth density having mean $\boldsymbol a+(1-e)(1-c_\epsilon)\boldsymbol a/e$. This mean remains interior for sufficiently small smoothing, and can be realized by a von Mises--Fisher density. The mixture restores the mean exactly and converges weakly to the atomic measure. Repeat for the other sector. The determinant in eq.~\eqref{eq:dispersion-general} converges uniformly on compact subsets of the upper half-plane at a fixed wavevector; Rouch\'e's theorem then preserves an isolated growing zero within any sufficiently small enclosing contour. Taking successively accurate atomic witnesses proves equality of the smooth and atomic suprema for interior means. Pure boundary means require atoms. A common density cap or finite wavevector restriction would alter the admissible set.

\paragraph{Species-compatible extrema and prescribed-wavevector compactness.}
\label{supp-app:physical}
The metric $J_0=\operatorname{diag}(-1,1,1,1)$ obeys $L_0^{\mathsf T}J_0=J_0L_0$. The generalized eigenspaces in the upper half-plane are mutually $J_0$-orthogonal and collectively neutral. Indeed, if $V$ spans their direct sum and $L_0V=VA$ with $\operatorname{spec}A$ in the upper half-plane, then $A^\dagger(V^\dagger J_0V)=(V^\dagger J_0V)A$. The spectra of $A^\dagger$ and $A$ are disjoint, so the homogeneous Sylvester equation has only the zero solution (equivalently, triangularize both coefficient matrices). A totally neutral subspace has dimension at most one because its projection onto the single negative coordinate is injective. Thus a growing eigenvalue is algebraically simple. Neutrality makes the first component of a growing eigenvector nonzero, so normalize it to $(1,\boldsymbol w^{\mathsf T})^{\mathsf T}$ with $\boldsymbol w^\dagger\boldsymbol w=1$. In the zero-mode matrix $L_0$ (with the factor $\mu$ removed), a perturbation of the signed pressure by $Y$ changes its spatial block by $Y$. Since $L_0$ is real and $J_0$-self-adjoint, the transpose left eigenvector is $(-1,\boldsymbol w^{\mathsf T})$. Restoring the factor $\mu$, its growth derivative in a real symmetric pressure perturbation $Y$ is $\mu\operatorname{tr}(GY)$, where $G=\operatorname{Im}[\boldsymbol w\boldsymbol w^{\mathsf T}/(\boldsymbol w^{\mathsf T}\boldsymbol w-1)]$. The denominator is nonzero by simplicity. At a positive global maximum, feasible line segments to any other residual tensor have nonpositive one-sided growth derivative. Thus $X_+$ and $X_-$ must maximize and minimize this linear functional on their fixed-trace PSD sets. Write $\boldsymbol w=\boldsymbol p+i\boldsymbol q$ and $c_w=(\boldsymbol w^{\mathsf T}\boldsymbol w-1)^{-1}$. The gradient has the real factorization
\[
 G=[\boldsymbol p\ \boldsymbol q]
 \begin{pmatrix}\operatorname{Im}c_w&\operatorname{Re}c_w\\
 \operatorname{Re}c_w&-\operatorname{Im}c_w\end{pmatrix}
 [\boldsymbol p\ \boldsymbol q]^{\mathsf T}.
\]
If $\boldsymbol p,\boldsymbol q$ are independent, the middle matrix has determinant $-|c_w|^2$; hence the positive and negative extreme eigenvalues of $G$ are simple and both residuals are rank one (unless their traces vanish). If $\boldsymbol w=\alpha\boldsymbol u_0$ with real unit $\boldsymbol u_0$, $|\alpha|=1$, the spatial eigenvalue equation gives $D\boldsymbol u_0=\lambda\boldsymbol u_0+\bar\alpha\boldsymbol g$. Its imaginary part is $\operatorname{Im}\lambda\,\boldsymbol u_0-\sin\theta\,\boldsymbol g=0$, where $\alpha=e^{i\theta}$. Since $\operatorname{Im}\lambda>0$, $\sin\theta\ne0$ and $\boldsymbol g$ is parallel to $\boldsymbol u_0$; the real part then makes $D\boldsymbol u_0$ parallel as well. Writing $\alpha=e^{i\theta}$ gives $G=-(\cot\theta/2)\boldsymbol u_0\boldsymbol u_0^{\mathsf T}$. For nonzero $\cot\theta$, one residual is aligned with $\boldsymbol u_0$ and the other perpendicular to it. The latter can be replaced by a rank-one tensor without changing the eigenpair. A vanishing derivative corresponds to $\alpha$ purely imaginary and flux saturation, treated separately. When maximum growth is zero, every completion has zero growth. This proves eq.~\eqref{eq:rank-one-optimum} in its stated domain.

For saturation, let $X=R\boldsymbol x\boldsymbol x^{\mathsf T}$, $|\boldsymbol x|=1$. Then $|X\boldsymbol u-R\boldsymbol u/2|=R/2$. Conversely, for any point $\boldsymbol p$ of this sphere, $|\boldsymbol p|^2=R\boldsymbol u\cdot\boldsymbol p$. If $\boldsymbol p\ne0$, choosing $\boldsymbol x=\boldsymbol p/|\boldsymbol p|$ realizes it; if $\boldsymbol p=0$, choose a perpendicular direction. The result also holds for $R=0$. The difference of two such spheres fills the closed shell of radii $|R_+-R_-|/2$ and $(R_++R_-)/2$ about $(R_+-R_-)\boldsymbol u/2$, by the triangle inequalities and rotational symmetry. Consequently, for $\boldsymbol g\ne0$ rank-one residuals attain the flux ceiling if and only if
\[
 \frac{|R_+-R_-|}{2}\le
 |a\boldsymbol u-B\boldsymbol u-(R_+-R_-)\boldsymbol u/2|
 \le\frac{R_++R_-}{2}.
\]
The unrestricted PSD domain requires only the outer inequality. This supplies an exact geometric obstruction to extending eq.~\eqref{eq:rank-one-optimum} to all saturated inputs. At zero flux, $L_0$ is real symmetric and its spectrum is real.

For a growing root at prescribed real $\boldsymbol k$, use $\phi$ from eq.~\eqref{eq:phi-response}. Its real and imaginary parts, together with the three components of $\boldsymbol v$, give eleven real coordinates. The relation $\omega\phi_0-\boldsymbol k\cdot\boldsymbol\phi=u^{\mathsf T}JQ$ imposes two independent affine constraints: multiplication by $\omega$ on the complex scalar $\phi_0$ has real determinant $|\omega|^2>0$. The image of the sphere is compact; its expectation under each normalized nonzero species measure belongs to its convex hull. Zero-mass species contribute nothing. In the common-heavy (CH) domain the identical heavy measures may be represented by one shared feasible atomic measure, preserving their cancellation. Carath\'eodory's theorem in affine dimension at most nine therefore preserves the flux and the response on $Q$ with at most ten atoms per species. Restoring each mass preserves $\mathcal D(\omega,\boldsymbol k)Q=0$. This is a sufficient support bound, not a minimal atom count.

At fixed real $\boldsymbol k$, the frequency modulus is bounded by $|\boldsymbol k|+2\mu M$, by the streaming norm and the interaction kernel bound, with $M=\sum_i N_i$ the total mass. Each species measure lies in a weakly compact fixed-mass set with closed flux constraints. A maximizing sequence with positive limiting growth has a convergent subsequence of measures and frequencies, and the continuous bounded dispersion kernels converge uniformly in angle near that nonreal frequency. Hence the determinant vanishes at the limit. This also proves upper semicontinuity under changes in $\boldsymbol k$. For lower semicontinuity, hold an attaining completion fixed and enclose an isolated growing root with a small circle in the upper half-plane. The determinant is analytic there and tends to one at imaginary infinity, so its roots are isolated. Uniform convergence on the circle and Rouch\'e's theorem preserve a root as $\boldsymbol k$ varies. At zero growth, lower semicontinuity follows from nonnegativity. Together these properties establish continuity of the optimized growth, independently of angular closure.

\paragraph{Directional enclosures.}
Using $z=\omega/\mu$, $\boldsymbol\ell=\boldsymbol k/\mu$ and real $c$, the residual matrix in eq.~\eqref{eq:directional-residual} is
\[
 E=-\int_{S^2}\frac{(\boldsymbol\ell\cdot\boldsymbol v-c)u u^{\mathsf T}J}
 {z-\boldsymbol\ell\cdot\boldsymbol v}\,dG.
\]
The norm of $uu^{\mathsf T}J$ is two. For each nonzero species, the normalized variance of $\boldsymbol\ell\cdot\boldsymbol v$ is bounded by $|\boldsymbol\ell|^2r_i/N_i$, since its residual pressure is PSD with trace $r_i$. Cauchy--Schwarz applied to the absolute streaming displacement from $c$, and the denominator bound $|z-\boldsymbol\ell\cdot\boldsymbol v|\ge\eta=\operatorname{Im}z$, give the stated $J_1$ estimate. The imaginary part of the projected eigenvector equation yields $\eta\leq|\boldsymbol g|+2J_1/\eta$. For $\eta>u_0$, the nonreal conjugate pair, if present, contributes at least $(\eta-\beta)(\eta+\beta)$ to the determinant modulus, with $\beta\leq u_0$; each real eigenvalue contributes at least $\eta$. The determinant modulus is thus at least $\eta^2(\eta^2-u_0^2)$, also when all eigenvalues are real. The largest three singular values are bounded by $|\boldsymbol\ell|+|c|+4M$ using $|z|\leq|\boldsymbol\ell|+2M$ and $\|L_0\|_2\leq2M$. Dividing the determinant bound by their product bounds the smallest singular value from below and gives eq.~\eqref{eq:directional-det}. The resulting enclosures do not assert exact optimization at prescribed wavevectors.

\section{Computational methods and numerical verification}
\label{supp-app:numerics}
\paragraph{Input and normalization.}
The Emu extracts contain the released \texttt{F4\_initial(1|ccm)} and \texttt{growthRate(1|s)} arrays, obtained after verification of the compressed Emu archive against its published MD5 \cite{RichersData2024}. The first contains the local-frame density and flux components; the second supplies the archived rates for comparison and case inclusion. For the \(256^3\) Spectral Einstein Code (SpEC) level-0 grid, the slice lies at \(y\)-index \(127\). Of its \(65\,536\) positions, \(14\,884\) are omitted because source fields are unavailable or the moments fail the finite, positive, realizable input checks, including positions covered by higher refinement. The reconstructed crossing label is evaluated after the input-moment checks. For densities expressed in \(\mathrm{cm}^{-3}\), the scale \(\mu\sqrt{N_+N_-}\) is converted to \(\mathrm{s}^{-1}\) by multiplying \(\sqrt{N_+N_-}\) by \(\sqrt{2}G_{\mathrm F}(\hbar c)^3/\hbar\).

\paragraph{Pressure completions and thresholds.}
The Levermore pressure at flux factor \(f=|\boldsymbol F|/N\) is \cite{Levermore1984}
\begin{equation}
 \chi=\frac{3+4f^2}{5+2\sqrt{4-3f^2}},\qquad
 P=N\left[\frac{1-\chi}{2}I_3+
 \frac{3\chi-1}{2}\widehat{\boldsymbol F}\widehat{\boldsymbol F}^{\mathsf T}\right].
 \label{supp-eq:closure}
\end{equation}
At vanishing flux, the tensor is \(NI_3/3\). Grouped Levermore applies this mapping after the moments are organized into positive and negative sectors, using their summed first moments. Species-wise Levermore instead sums signed pressure contributions computed for each individual species. Both use eq.~\eqref{eq:zero-mode} for the eigenvalues at shifted $\boldsymbol k=0$, not at necessarily vanishing physical wavevector.

Alongside the aligned witness we test a fixed set of 83 grouped completions, comprising grouped Levermore, isotropic residuals \(X_\pm=r_\pm I_3/3\), and 81 pairs of rank-one residuals \(X_\pm=r_\pm\boldsymbol d_\pm\boldsymbol d_\pm^{\mathsf T}\). The nine directions in each sector are the three axes of an orthonormal frame from \(\boldsymbol G_1\) and the flux plane, plus the six normalized pairwise sum and difference directions. For degenerate frames, Cartesian directions define the orthonormal basis. A separate species-compatible construction preserves the source moments by using a common completion for the equal heavy species and solving in the electron sector. These trial tensors provide feasible zero-mode rates; the certified lower endpoints use the corresponding root enclosures rather than unrounded numerical eigenvalues. The upper endpoint is independent of the finite set of trial completions. We use \(10^{-10}\) in normalized units to treat small numerical imaginary parts as zero. In the geometric--Schur and zero-mode threshold sweeps, the interval endpoints are sorted with the same left-open, right-closed exclusion convention as eq.~\eqref{eq:screen}. The pointwise-optimal comparisons in section~\ref{sec:mergers} instead use the certified spectral-norm endpoints.

\paragraph{Maximum-entropy (ME) profiles and angular roots.}
For species \(b\) we use \cite{Minerbo1978,Richers2024}
\begin{equation}
 \frac{dF_b}{d\Omega}
 =\frac{N_b Z_b}{4\pi\sinh Z_b}\exp(Z_b\widehat{\boldsymbol F}_b\cdot\boldsymbol v),
 \qquad \coth Z_b-\frac1{Z_b}=\frac{|\boldsymbol F_b|}{N_b},
 \label{supp-eq:me}
\end{equation}
with its isotropic limit at \(Z_b=0\). This density formula applies for $N_b>0$ and a flux factor below unity; a unit flux factor is the weak single-beam limit, and a zero-mass species is omitted. For the ME crossing classification \cite{Richers2022}, we use the two-profile criterion derived in appendix~\ref{app:numerics} of the main article. The equal reconstructed heavy-flavor profiles cancel in this test; it does not apply to four independent angular distributions.

The 45-profile benchmark uses seven equally spaced quantiles from \(0.05\) to \(0.95\) in each grouped-Levermore subset, defined by whether its zero-mode rate is positive. The quantiles are computed from the normalized growth rates in the released data. The state with the largest geometric-bound reduction is also included. The root equation for a growing mode is
\begin{equation}
 \det\!\left[I_4+\mu\int
 \frac{\boldsymbol w\boldsymbol w^{\mathsf T}J}{\omega-\boldsymbol k\cdot\boldsymbol v}\,dG\right]=0,
 \qquad \boldsymbol w=(1,\boldsymbol v)^{\mathsf T},\quad J=\operatorname{diag}(1,-1,-1,-1).
 \label{supp-eq:det}
\end{equation}
It follows by substituting the angular solution of eq.~\eqref{eq:fast} into its four moments \cite{Izaguirre2017,Capozzi2019}. The initial axial scan uses \(151\) equally spaced normalized \(k_z\) values on \([-0.75,0.75]\). For oblique continuation we use 26 normalized Cartesian seed directions and offsets \(0.035,\ 0.075,\ 0.15\), then refine locally in all three components. We evaluate the final roots at 64, 96 and 128 polar quadrature nodes with twice as many azimuthal nodes. The rotational-consistency test rotates both the wavevector and angular profiles relative to the quadrature. These finite scans and local continuations give sampled growing roots, not an exhaustive root count or a certified maximum over wavevectors.

\paragraph{Independent spectral verification.}
The grouped spectral calculation was repeated for all 75,279 input states using the symmetric Gram matrix rather than the singular-value algorithm. The maximum absolute difference in normalized growth is $1.33\times10^{-15}$. Exact rational shifted-polynomial tests independently confirm the 75,279 stored spectral intervals, with maximum relative rate width $1.743\times10^{-10}$. These intervals concern arithmetic at the stored moments, not uncertainty in the transport solution.

All 400 archived four-beam witnesses were reevaluated with 65 decimal digits after removing a common real streaming shift; the largest difference from the stored rate is $7.50\times10^{-11}$ in the normalized test units. The inputs to these witnesses were constructed in floating-point arithmetic. A further 144 equal-mean and 240 distinct-mean configurations test limiting and near-degenerate cases. Three equal-mean sequences constructed entirely with 110-digit arithmetic use five compensating-atom weights between $10^{-4}$ and $10^{-28}$. The largest tested dimensionless wavevector norm is $5.46\times10^{29}$; at weight $10^{-28}$ the worst relative shortfall from the target is $7.43\times10^{-29}$. These tests support the limiting proof in S1, but do not determine a universal convergence exponent or establish finite-wavevector attainment.

For the zero mode, 32 cases (24 synthetic and eight transport-derived) compare full PSD factor-space multistart searches with rank-one searches. The 20 nonsaturated cases agree within $3.06\times10^{-14}$ in the test eigenvalues of $L_0$. The saturated example discussed in the main article has target distance $0.242255$ and inner shell radius $0.442990$; the exclusion of rank-one saturation follows from the geometric criterion, independently of numerical optimization. The searches themselves do not certify global optima. Recomputed spectra of 150,558 initial and 1,952 targeted feasible pressure witnesses agree with stored root centers to within $7.91\times10^{-15}$ in the archived normalized units. The analytical saturation flags agree in all states. All 1,129,185 directional bracket records satisfy finite, nonnegative endpoint ordering and the grouped all-wavevector ceiling within the recorded numerical tolerance. The 430,326 improvements (relative decrease greater than $10^{-8}$ from the corresponding domain-specific all-wavevector upper estimate) and 207,310 gaps of at most one percent are reproduced. This checks the consistency of the archived brackets; it does not repeat the outward-rounded root certification for each entry.

\begin{figure}[t]
\centering\includegraphics[width=.92\textwidth]{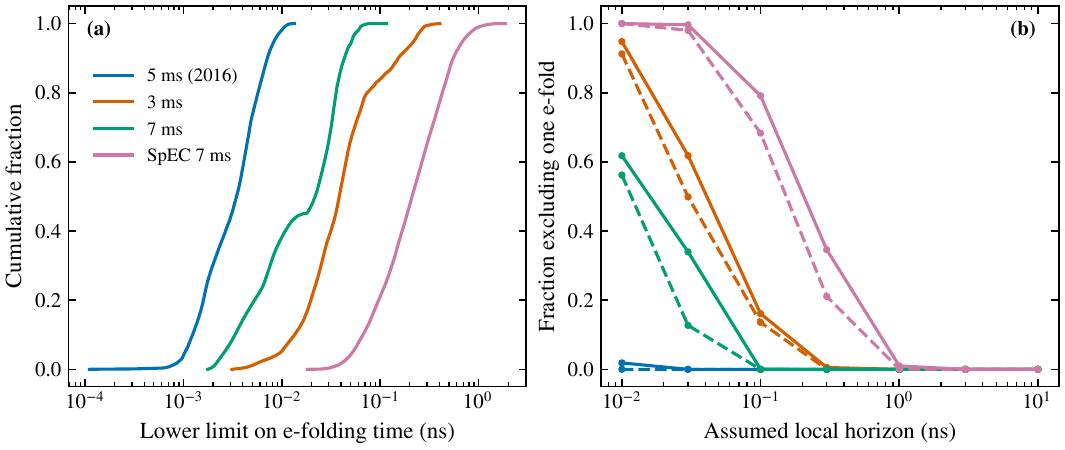}
\caption{(a) Empirical distributions of the lower limit $1/U_{\rm opt}$ on modal e-folding time. (b) Fractions of stored states excluding one modal e-fold at each tested horizon (solid: exact ceiling; dashed: prior combined ceiling). Lines connect the discrete tested horizons. Exclusions use the assumed duration and frozen collisionless background; they do not measure stability or actual transport times.}
\label{supp-fig:timescale}
\end{figure}

\paragraph{Conditional growth-time screening.}
For a fixed background, the criterion in section~\ref{sec:mergers} follows from $\gamma\le U_{\rm opt}$. A zero ceiling excludes all positive modal rates. For positive ceilings, $1/U_{\rm opt}$ is a lower limit on the e-folding time, not an estimate of the actual time. For each of the 75,279 stored states, we compare the previous combined geometric--Schur ceiling and the exact grouped ceiling against $m/T$, for $m=1,5,10$ and $T=0.01,0.03,0.1,0.3,1,3,10\,\mathrm{ns}$. The strict exclusion test is $U<m/T$; equality is not excluded. Rational spectral enclosures, density and flux factors, and nominal dimensional conversion constants resolve all comparisons. Figure~\ref{supp-fig:timescale} shows the resulting lower limits and one-e-fold screening curves. The durations are prescribed screening parameters, distinct from transport residence times. For the SpEC slice, the five absorption-proxy thresholds are tested in the same manner; the proxy is positive in all retained cells. Neither an upper growth bound above the proxy nor a failed exclusion implies a growing mode or negligible collisions. The two ceiling comparisons are resolved for all 1,580,859 state--criterion pairs and 253,260 state--proxy pairs under the nominal constants. For the SpEC slice, the largest additional count among the tested criteria is 7,346 at five e-folds in one ns. The logarithmic decomposition $\log(U_{\rm opt}/U_{\rm ref})=\log(\mu\sqrt{N_+N_-}/U_{\rm ref})+\log\|H\|_2$, with a fixed reference rate $U_{\rm ref}>0$, separates density-scale variance, geometry variance and twice their covariance. Dividing these terms by the total variance gives fractions $0.887862$, $0.193298$ and $-0.081159$ for the SpEC slice (rounded independently). The negative covariance term indicates partial cancellation between the logarithmic density and geometry variations across the retained cells. These are descriptive variance terms, not causal contributions.

\subsection{Additional reproducibility benchmarks}
The reproducibility material contains the computational routines, numerical outputs and provenance records for the following benchmarks. The upstream transport input is identified by DOI \texttt{10.5281/zenodo.13679313}.

\paragraph{Grouped norm and finite-cap search.} Independent checks include 12,000 moment tuples (maximum characteristic-polynomial residual $5.61\times10^{-14}$), 2,000 four-atom witnesses (maximum relative shortfall $8.70\times10^{-7}$), and 15 equal-mean high-precision limiting cases. For the finite-cap survey (seed 2901), 120 synthetic tuples are split equally into four families. For each tuple, 64 chord pairs (24 perturbed singular-vector directions and 40 random directions) are tested; equal and nearly equal families also use compensating masses $10^{-2},10^{-4},10^{-6}$. Least-squares streaming alignment is clipped to each cap; zero, clipped alignment and six random directions at the cap and 0.3 times the cap are evaluated. Previous best values are retained in nested balls. The eleven caps are zero and powers of ten from $10^{-3}$ to $10^6$. The 1,848,000 matrix evaluations include repeated trials. All 120 selected 99\% witnesses are replayed at 55 digits from stored floating-point inputs; maximum moment error is $9.23\times10^{-16}$. The maximum absolute cap excess due to roundoff is $2.33\times10^{-10}$. Neither the finite search nor the replay is an interval certificate of exact finite-cap attainment.

\paragraph{Reconstructed kinetic benchmark.} Seed 3001 selects ten states per quintile, with strata defined by archived rate divided by ceiling for Emu and dimensional ceiling for SpEC. In the original, separate searches each model uses 32 random chord profiles and one pressure-matched atomic surrogate. The surrogate matches the ME pressure but is not the continuous ME angular distribution; their nonzero-wavevector spectra need not agree. For flux factor $r$ and longitudinal ME pressure fraction $q$, the surrogate has a pole and four equally spaced ring atoms, with ring cosine $x=(r-q)/(1-r)$ and pole weight $(r-x)/(1-x)$ (pure-beam limits treated separately). Common-heavy profiles share the heavy angular measure. The common wavevector set consists of zero, five archived fixed modes and twelve seeded directions at each of norms 1, 10, 100 and 1000. The angular-space and pressure-tensor zero-mode solvers agree within $6.19\times10^{-14}$; maximum moment and pressure errors are $7.77\times10^{-16}$ and $2.22\times10^{-16}$. Forty stored witnesses replayed at 55 digits agree within $4.57\times10^{-14}$. These are reconstructed, not independently transported, distributions.

\paragraph{Certified bracket refinement.} Seed 3101 selects 500 archived cases with gap above 1\%, stratified by dataset, species domain and four larger sampled nonzero wavevectors. Each case uses five archived same-model mode starts, 128 random restarts and 384 perturbations (64 at each scale 0.5, 0.2, 0.08, 0.03, 0.01, 0.003). The inherited outward-rounded eigenbasis residual/Gershgorin isolation test certifies the chosen growing root. The larger of the initial and refined certified lower endpoints is retained, with the upper endpoint unchanged. Fifty witnesses independently reconstructed from binary64 moments and directions at 55 digits lie within their certified disks (maximum root discrepancy $2.39\times10^{-15}$). The per-mode median widths before and after refinement are 34.32/33.25, 50.94/50.93, 64.85/47.13 and 55.96/45.52\%, for normalized modes $k_z=0.01,0.1,0.5$ and $k_x=0.5$. No new 1\% brackets are obtained.

\paragraph{Physical screening.} Exact rational comparisons use inherited squared ceiling enclosures and nominal conversion constants; exclusion is strict, $UT<m$. The extended grid contains 44 criteria and 75,279 states; all 84 overlapping previously reported aggregate rows agree. Conditional wavelength intervals for the 400 witnesses from the original reconstructed kinetic benchmark (not the later nested winners) use assumed normalized matter-current caps 0.1, 1 and 10; these analytic triangle bounds are evaluated in floating point, not outward-rounded arithmetic. The absorption proxy is not a collision operator. Numerical cross-checks include high-precision reevaluation of 210 witnesses across the three additional spectral benchmarks. These checks cover selected witnesses rather than a full repetition of the production survey or recertification of the upstream data. The reproducibility material specifies the numerical procedures and their scope.

\subsection{Species framework and targeted robustness checks}
For the species block matrix with zero-mass species omitted, interval Cholesky of $\lambda I-H_{\rm sp}^{\mathsf T}H_{\rm sp}$ certifies the norm cap $\sqrt\lambda$; the Frobenius norm is a fallback. The CH recalculation reproduces all 75,279 archived interval caps; the maximum nominal singular-value decomposition (SVD) discrepancy is $1.81\times10^{-10}$ in grouped normalized units.

\paragraph{Two-sector Schur exclusion.} Use $\mu=1$ and the grouped density normalization. Let $p,m>0$ be normalized sector masses, $\boldsymbol x,\boldsymbol y$ their mean velocities, $s=1-|\boldsymbol x|^2$ and $t=1-|\boldsymbol y|^2$ their total variances, $b=\sqrt{pm}(1-\boldsymbol x\cdot\boldsymbol y)$, $D=(\boldsymbol k\cdot\boldsymbol x-ps-\boldsymbol k\cdot\boldsymbol y-mt)/2$, $h=D^2-b^2$, $c=\sqrt{pmst}$ and $d=|D|+b$. After subtracting a real center the constant block is $A=\left(\begin{smallmatrix}D&-b\\b&-D\end{smallmatrix}\right)$, with $A^2=hI$. For $\eta=\operatorname{Im}z>\max(c,\sqrt{\max(0,-h)})$, the fluctuation resolvent is bounded by $1/(\eta-c)$. The constant resolvent satisfies
\begin{equation}
 \|(zI-A)^{-1}\|_2\leq\frac{\eta+d}{\eta^2-\max(0,-h)}.
\end{equation}
Indeed $(zI-A)^{-1}=(zI+A)/(z^2-h)$. For $h\leq0$ use the reverse triangle inequality and monotonicity in $|z|\geq\eta$; for $h\geq0$ use $|z^2-h|\geq\eta|z|$ (split $|\operatorname{Re}z|\leq\eta$ and its complement) and $|z^2-h|\geq\eta^2$. The product of off-block norms is bounded by $E=\|B\|_F^2$, with
\begin{equation}
 B=\begin{pmatrix}\sqrt{s}|\boldsymbol k+p\boldsymbol x|&\sqrt{pms}|\boldsymbol y|\\
 \sqrt{pmt}|\boldsymbol x|&\sqrt{t}|\boldsymbol k-m\boldsymbol y|\end{pmatrix}.
\end{equation}
The sign metric relates the reverse block to the adjoint by unitary sign matrices, so both off-block norms have the same bound. Schur elimination gives\[ (\eta^2-\max(0,-h))(\eta-c)\leq E(\eta+d). \] Taking component norms before the Euclidean norm improves the intermediate estimate to $E'=\|B\|_2^2\leq E$.

For a candidate $q>\max(c,\sqrt{\max(0,-h)})$ put $T=q^2$, $r=E'/(q-c)$, $L=2(T-h-r^2)$ and $Q=(T+h)^2-2r^2(T+D^2+b^2)+r^4$. The determinant of $(zI-A)^*(zI-A)-r^2I$ at $\eta=q$ is $u^2+Lu+Q$, $u=(\operatorname{Re}z)^2$. Sufficient exclusion conditions are
\begin{equation}
 Q-\tfrac14\max(0,-L)^2>0,\quad T+D^2+b^2-r^2>0,\quad T+h-r^2>0.
\end{equation}
The first two imply positive definiteness at $q$; the third ensures the determinant increases with $\eta^2$ above $q$, as does the trace. Thus $\sigma_{\min}(zI-A)>r$ throughout that half-plane, excluding roots by Schur elimination. Bisection proposes endpoints only; strict outward-rounded tests decide acceptance. If no smaller endpoint is certified, the archived upper bound is retained. For independent species the grouped test transfers by domain inclusion, not by a new four-species derivation. Neither this test nor the improved coupling estimate tightens the archived combined upper endpoints in the tested 500 and 12,000 comparisons (12 overlapping state--model--mode combinations, hence 12,488 distinct combinations). Synthetic checks of the singular-value criterion (1,303,760 evaluations on 81,485 accepted parameter sets) find no numerical violation; these checks are not a proof.

\paragraph{Similarity and root certificates.} For $|\boldsymbol w|<1$ put $C=(1+|\boldsymbol w|^2)/(1-|\boldsymbol w|^2)$, $\boldsymbol b=2\boldsymbol w/(1-|\boldsymbol w|^2)$ and $M=I+2\boldsymbol w\boldsymbol w^{\mathsf T}/(1-|\boldsymbol w|^2)$. The symmetric Lorentz similarity with blocks $(C,\boldsymbol b^{\mathsf T};\boldsymbol b,M)$ preserves the signature metric. For central pressure $D_0=B_0+(R_+-R_- )I/2$ (here $B_0$ is the signed mean pressure), the transformed off-diagonal vector is $\boldsymbol q=(-CG_0+\boldsymbol b\cdot\boldsymbol g)\boldsymbol b+M(C\boldsymbol g-D_0\boldsymbol b)$ up to sign. The residual pressure action is bounded by a ball of radius $(R_++R_-)|\boldsymbol b|/2$. After transformation its squared semiaxes are $A_2=C^2 C_2$ and $C_2=((R_++R_-)|\boldsymbol b|/2)^2$. Completing squares gives the squared norm cap $|\boldsymbol q|^2+\ell+A_2|\boldsymbol q_\parallel|^2/(\ell-A_2)+C_2|\boldsymbol q_\perp|^2/(\ell-C_2)$ for $\ell>\max(A_2,C_2)$, with components along and perpendicular to the boost direction. Its square root, minimized with $|\boldsymbol g|$, is a zero-mode upper estimate $u$. With directional residual norm $2J_1/\eta$ (where $J_1$ is the directional moment sum defined in the main article) the similarity gives $\eta\leq(u+\sqrt{u^2+8\kappa J_1})/2$, $\kappa=((1+|\boldsymbol w|)/(1-|\boldsymbol w|))^2$.
For a feasible witness matrix $L_*$ enclosed entrywise by intervals, a square approximate eigenbasis $V$, diagonal matrix of approximate eigenvalues $D_*$ and approximate inverse $R$, let $\epsilon=\|RV-I\|_\infty<1$, $e=\|R(L_*V-VD_*)\|_\infty$. The condition on $RV-I$ ensures invertibility of $V$ and gives $\|V^{-1}L_*V-D_*\|_\infty\leq e/(1-\epsilon)$ by the Neumann-series bound. An outward-rounded common radius bounds Gershgorin disks; a disk separated from all others by center distances exceeding twice that radius contains one root. Its imaginary center minus radius gives a certified lower endpoint when positive.

\paragraph{Boundary stress and nested searches.} The boundary survey uses 80 synthetic cases (20 per family) and 40 selected merger moments, with mass ratios reaching $10^{\pm10}$ and perturbations down to $10^{-11}$. Thirteen nested caps span zero and $10^{-3}$ through $10^8$. Among 1,182,480 eigenvalue evaluations and 221 independent 65-digit reevaluations, the numbers reaching the 99\% threshold are 17, 19, 20, 14 and 40 for near-pure, mass-asymmetric, near-equal, near-pure equal and merger cases, respectively. The maximum growth discrepancy relative to the ceiling is $2.785\times10^{-4}$; the rounded cap excess is $1.49\times10^{-8}$. These are not interval certificates. Exact pure beams were not included in this numerical survey. The nested kinetic benchmark (seed 3701) retains both previously optimal sampled profiles for the same 200 states and adds 16 chord profiles per model per state, using the same 54 shifted wavevectors (367,200 evaluations including replay). For the equal-heavy-moment inputs, every CH profile is also feasible in the independent-species (IS) domain. The IS sampled maximum is therefore taken over the union of both sets of profiles, at each tested wavevector. The ordering of these sampled maxima is guaranteed by construction, not evidence of global optimization. The 106 selected maximizing witnesses reevaluated at 55 digits have maximum absolute normalized growth discrepancy $2.02\times10^{-14}$. All 66 inherited CH maximizing witnesses are included. The refined IS and CH estimates exceed their respective initial nested maxima in 64 and 71 states. The 200-state stratified sample is not population weighted. No original angular transport data or matched archived wavevectors were used; the comparison to archived rates is not a matched kinetic validation.

\FloatBarrier
\end{document}